\documentclass[a4paper,11pt]{article}
\pdfoutput=1 

\usepackage{jcappub}
\usepackage[toc,page]{appendix}
\usepackage{subcaption}
\usepackage{enumerate}
\usepackage{amsmath}

\usepackage{graphicx}         
\usepackage{multirow}
\usepackage{braket}
\usepackage[T1]{fontenc} 
\usepackage[table]{xcolor}
\usepackage{float}
\usepackage{comment}
\usepackage{physics}
\usepackage{soul}
\usepackage[svgnames]{xcolor}

\usepackage{booktabs}

\usepackage[section]{placeins}

\newcommand{\mb}[1]{\texorpdfstring{\textcolor{blue}{[MB: #1]}}{}}

\def\ps{\mathcal{P}_{_{\mathrm{S}}}}

\def\ph{\mathcal{P}_{h}}

\def\cI{{\mathcal I}}

\def\fpbh{f_{_{\mathrm{PBH}}}}

\def\vk{{\bm{k}}}

\def\vq{{\bm{q}}}

\def\d{{\mathrm{d}}}

\newcommand{\lp}{\left(}
\newcommand{\rp}{\right)}
\newcommand{\lc}{\left[}
\newcommand{\rc}{\right]}

\newcommand{\al}{\alpha}
\newcommand{\del}{\delta}
\newcommand{\s}{\sigma}
\newcommand{\pp}{\phi_0}

\newcommand{\dncmb}{\Delta N_{\textrm{CMB}}}

\newcommand{\calP}{{\mathcal{P}}}
\newcommand{\pzeta}{{\mathcal{P}}_{\zeta}}
\newcommand{\ogw}{\Omega_{\mathrm{GW}}}
\newcommand{\impc}{\mathrm{Mpc}^{-1}}

\newcommand{\fnl}{f_{\mathrm{NL}}}
\newcommand{\fnlo}{f_{\mathrm{NL}}^{\mathrm{local}}}

\hypersetup{pdftitle={Constraining Singular \texorpdfstring{$\alpha$}{alpha}-Attractors}}
\usepackage{bm}
\DeclareUnicodeCharacter{2212}{-}
\renewcommand{\arraystretch}{1.15}

\title{\boldmath Observational predictions and constraints for USR in Singular $\alpha$-Attractor models}

\author[a, b]{Michael Bacchi,}
\author[d, e]{Luiz Filipe Guimarães}
\author[a, c]{and Felipe T. Falciano}

\affiliation{$^{a}$PPGCosmo, CCE, Universidade Federal do Espírito Santo (UFES), \\
Av. Fernando Ferrari, 540, CEP 29.075-910, Vitória, ES, Brazil}
\affiliation{$^{b}$Institute of Cosmology \& Gravitation, University of Portsmouth, \\
Burnaby Road, Portsmouth, PO1 3FX, UK}
\affiliation{$^{c}$Brazilian Center for Research in Physics (CBPF), \\ Dr. Xavier Sigaud st. 150, zip 22290-180, Rio de Janeiro, RJ, Brazil}
\affiliation{$^{d}$Department of Physics, Universidade Estadual de Londrina (UEL), \\  Rod. Celso Garcia Cid, Km 380, 86057-970 Londrina, PR, Brazil}
\affiliation{$^{e}$Department of Physics, Federal Rural University of Rio de Janeiro (UFRRJ), \\ Cx. Postal 23851, BR 465 Km 7, 23890-000 Seropédica - RJ, Brazil}

\emailAdd{michael.bacchi@edu.ufes.br}
\emailAdd{luizfilipe@ufrrj.br}
\emailAdd{ftovar@cbpf.br}

\abstract{
In light of the most recent ACT data release, we study a singular $\alpha$-attractor model of inflation, compatible with the larger values of the spectral index now favoured by the data, in which a Gaussian bump in the potential induces a phase of ultra slow-roll (USR). The departure from the slow-roll attractor amplifies the scalar power spectrum at small scales, opening the possibility of producing primordial black holes (PBHs) and scalar-induced gravitational waves (SIGWs). USR models are usually explored through benchmark choices of their parameters. Here, instead, we perform a systematic exploration of the parameter space and constrain it with observational data, following the approach previously applied to a multi-field model. We compute the background evolution, the power spectrum and the bispectrum. Then, we impose large-scale constraints at CMB scales, accounting for the uncertainty in the duration of reheating, and constrain the parameter space further with the abundance of PBHs. The models producing a significant enhancement occupy a narrow region of the parameter space, and the constraint on $n_s$ dominates the exclusion of models. The dependence on reheating is weaker than in the multi-field case, and the PBH overproduction has less constraining power than in the multi-field case. For the surviving models, we compute the signal-to-noise ratio of the SIGWs and find that a substantial fraction of them can be detected by future interferometers such as LISA, ET and BBO. This shows that the model can satisfy all large- and small-scale constraints while leading to testable predictions.
}

\begin{document}
	\maketitle
	\flushbottom

\section{Introduction}
\label{sec:introduction}

Cosmic inflation is the standard paradigm for the earliest stages of the Universe. Besides solving the horizon and flatness problems of the hot Big Bang, it provides the initial conditions for structure formation in the $\Lambda$CDM model: quantum fluctuations of the inflaton, stretched to super-horizon scales by the accelerated expansion, seed the primordial scalar and tensor perturbations.\footnote{
Alternatives include bouncing models~\cite{Allen:2004vz, Peter:2002cn, Peter:2008qz, Cai:2007qw}, which arise naturally in quantum cosmology~\cite{Pinto-Neto:2005pwn, Pinto-Neto:2012izz, Falciano:2015fja}, where perturbations can be evolved through the quantum phase~\cite{Vitenti:2012cx, Falciano:2013uaa} and can reproduce inflationary predictions~\cite{Guimaraes:2019sqf}; ekpyrotic models~\cite{Khoury:2001wf, Martin:2001ue}; and de Sitter expansion without an inflaton~\cite{Bertacca:2024zfb, Traforetti:2025cax}. A non-singular quantum phase can also precede inflation~\cite{Falciano:2007yf}.} Its success rests mainly on its agreement with observations of the cosmic microwave background (CMB)~\cite{Planck:2018jri}, which point towards an almost scale-invariant and Gaussian primordial power spectrum $\pzeta$. These observations particularly favor single-field slow-roll models, in which a single canonical scalar field slowly rolls down its potential, driving a quasi-de Sitter expansion.

The latest data release of the ACT collaboration~\cite{AtacamaCosmologyTelescope:2025blo}, combined with Planck and DESI data, has shifted the spectral index at CMB scales towards larger values, $n_s = 0.9752 \pm 0.0030$, compared with $n_s = 0.9649 \pm 0.0042$ from Planck alone~\cite{Planck:2018jri}. This shift challenges many inflationary models, and several attempts to reconcile them with the data have been put forward (see, e.g., Refs.~\cite{Qiu:2025iqm, Addazi:2025qra, Aoki:2025ywt}). Among the models most affected are the single-field $\alpha$-attractors, in particular the exponential T- and E-models~\cite{Kallosh:2013yoa,Kallosh:2016gqp}, which, unlike the polynomial P-models, cannot increase their predicted $n_s$ arbitrarily in their simplest form. Within the $\alpha$-attractor class, another possibility is offered by models whose potential is singular at the boundary of the moduli space on which they are defined. These singular $\alpha$-attractors, first introduced in Refs.~\cite{Linde:2017pwt, Linde:2018hmx}, have recently regained attention because they predict larger values of $n_s$ while keeping the tensor-to-scalar ratio $r$ within observational bounds~\cite{Kallosh:2025sji}. 

Large-scale observations, however, probe only a narrow window of $e$-folds of inflation, around the time when the largest observable scales exit the horizon. On shorter scales, the constraints on the statistics of primordial perturbations are much weaker~\cite{Gow:2020bzo}, leaving room for departures from the slow-roll behaviour. An enhanced scalar power spectrum or enhanced non-Gaussianity~\cite{Vennin:2024yzl} at these scales leads to a rich phenomenology. It can produce primordial black holes (PBHs)~\cite{Carr:1974nx}, which might account for a fraction, if not all, of the dark matter (see, e.g., the recent review~\cite{Green:2024bam}), and it sources gravitational waves (GWs) at second order in perturbation theory~\cite{Ananda:2006af,Baumann:2007zm}. Detecting and characterising this signal with current and future GW observatories would open a window on the part of inflation that lies beyond the reach of large-scale probes.

Two classes of models are most commonly used to enhance the power spectrum on small scales. In multi-field models, the enhancement arises from genuinely multi-field effects, such as turns in field space or the geometry of the field manifold \cite{Palma:2020ejf, Fumagalli:2020adf, Iacconi:2021ltm}. In single-field models, it requires a departure from slow roll, most notably a phase of ultra slow-roll (USR). During USR, the potential becomes effectively flat over a small range of field values; the inflaton decelerates abruptly and leaves the slow-roll attractor. The first slow-roll parameter then decreases rapidly, and the scalar perturbations are amplified exponentially \cite{Dimopoulos:2017ged}. A USR phase is usually obtained by introducing an inflection point \cite{Sabogal:2026qvy, Su:2025mam} or a Gaussian bump or dip \cite{Mishra:2019pzq, Zhao:2023zbg} in the potential, or by parameterising the evolution of the slow-roll parameters directly \cite{Ragavendra:2020sop, Ragavendra:2023ret, Ragavendra:2024yfp}. These models are, however, generally fine-tuned, and they are mostly studied as toy models, with parameters chosen to produce a desired small-scale signal rather than being constrained by observations.

In a previous work~\cite{Iacconi:2024hmg}, we confronted a multi-field model with large-scale observations, the PBH abundance, and the sensitivity of future GW detectors in a single, consistent analysis. Two results stood out. First, the observational predictions depend strongly on the duration of reheating, which sets the scale at which the CMB constraints apply. Second, the overproduction of PBHs imposes substantial constraints on the parameter space. It is natural to ask whether these features are specific to multi-field dynamics or whether they also hold for the other main class of models, those with a USR phase.

In this paper, we address this question for a concrete USR model. We consider the singular $\alpha$-attractor of Ref.~\cite{Kallosh:2025sji}, which is compatible with the latest determinations of $n_s$, and we generate a phase of USR by adding a Gaussian bump to its potential. Rather than tuning the parameters by hand, we constrain the parameter space of the model with observational data. We first reduce the five parameters of the model to a three-parameter family that captures the phenomenology of the peak, and we scan it with $130\, 000$ realizations. For each viable model, we account for the uncertainty in the duration of reheating and impose the large-scale constraints from CMB and $\mu$-distortions. We then compute the PBH mass function and abundance and impose $f_\text{PBH}\leq1$. Finally, we compute the spectrum of scalar-induced gravitational waves (SIGWs) and its signal-to-noise ratio for LISA and ET, and we comment on the prospects for SKA and BBO.

Our analysis shows, as expected, that the model is highly fine-tuned: only about $5\, 700$ of the $130\, 000$ realizations end inflation, and only $366$ produce a peak of the power spectrum above $10^{-4}$, all lying in a thin layer at the boundary of the region where inflation ends. For these models, the uncertainty in the duration of reheating allows the time when the CMB scale exited the horizon, $\Delta N_\text{CMB}$, to vary between about $47$ and $58$ e-folds. Among the large-scale constraints, the one on $n_s$ dominates the exclusion of models, whereas $\alpha_s$ alone excludes only $3$ of them, and $\mu$-distortions alone exclude none. On small scales, the PBH overproduction again is not as restrictive as in the multi-field models, since only around $20-30$ models are ruled out by this constraint. Finally, a substantial fraction of the models that satisfy all constraints produce a SIGW signal detectable by future observatories such as LISA and ET, even after accounting for astrophysical foregrounds.

Overall, our findings show that USR models can lead to the same phenomenology at small scales generated by other inflationary scenarios through different methods. However, when compared with multi-field models like the one in \cite{Iacconi:2024hmg}, our results suggest that the duration of reheating does not reduce the region in agreement with large-scale constraints; it only moves it inside the parameter space. At the same time, the upper bound on the overproduction of PBHs is less effective in ruling out models. Whether this can be elevated to a general property of all models presenting a phase of USR, or if it is just a consequence of the way we reduced the parameter space of this model, is still open to discussion. 

The paper is organized as follows. In Secs.~\ref{sec:background} and~\ref{sec:cosmological_perturbations}, we analyze the background and the scalar perturbations through the different dynamical stages, including the non-Gaussianity produced by the model. In Sec.~\ref{sec:parameter_space}, we discuss the effect of each parameter on the USR phase and reduce the parameter space. In Sec.~\ref{sec:reheating}, we relate the duration of reheating to the time when the CMB scales exit the horizon, and in Sec.~\ref{sec:large_scale} we constrain the parameter space with large-scale observations. In Sec.~\ref{sec:pbh}, we impose the bound on the PBH abundance, and in Sec.~\ref{sec:gw} we compute the SIGW signal of the surviving models and their detectability by future GW experiments. Appendix~\ref{sec:appendix_description} details the effect of each parameter varied independently, and Appendix~\ref{sec:appendix_relations} describes how the relations among the parameters are obtained.

The background evolution and the two- and three-point functions are computed numerically with the publicly available Python package \texttt{PyTransport}~\cite{Mulryne:2016mzv, Ronayne:2017qzn}. The PBH mass function and abundance are computed with \texttt{pbhstat}~\cite{Cole:2025tel}, and the SIGW spectrum with \texttt{SIGWfast}~\cite{Witkowski:2022mtg}.

\color{black}

\section{The model - overall dynamics and predictions}\label{sec:model}
\subsection{Gaussian Bump in the Singular \texorpdfstring{$\alpha$}{alpha}-attractor model}

Our starting point is the simplest singular T-model, with a potential of the form
\begin{align}
    V(Z, \bar{Z}) = V_0 Z \bar{Z} \lp 1 + \frac{\delta}{1 - Z \bar{Z}} \rp\,,
\end{align}
in terms of the disk variables $Z$.
In canonical variables, $Z = \exp \lp i \theta \rp \tanh \lp \phi / \sqrt{6\ \al} \rp$, and consequently, 
\begin{align}
    V(\phi) = V_0 \lc \tanh^{2}\left(\frac{\phi}{\sqrt{6 \alpha}}\right) + \delta \sinh^2\left(\frac{\phi}{\sqrt{6 \alpha}}\right) \rc \label{eq:potential_singular_alpha_1}.
\end{align}
Here, the second term inside the squared brackets, controlled by the parameter $\delta$, drives the potential's singular behaviour for large field values. Instead of an infinite plateau, as in the simplest $\alpha$-attractor T-model, the singular version presents exponential growth for large field values. For a fixed number of $e$-folds, a steeper potential at large field values requires a flatter plateau around CMB scales. Increasing $\delta$, which steepens the potential at large field values, therefore increases the spectral index $n_s$.
For example, as presented in Ref.~\cite{Kallosh:2025sji}, for $\delta =  5 \times 10^{-5}$, $\al = 1/3$, and CMB horizon crossing time $N_\text{CMB} =  55$ e-folds, the spectral index grows to $n_s = 0.99773$, which is considerably larger than the original prediction $n_s = 1 - 2/N_\text{CMB} = 0.963$ for the non-singular case. This increase in $n_s$ allows us to reconcile $\alpha$-attractor inflationary scenarios with the most recent results from the ACT collaboration, $n_s = 0.9752 \pm 0.0030$ \cite{AtacamaCosmologyTelescope:2025blo}. However, singular models also appear to increase the tensor-to-scalar ratio $r$ in comparison to the non-singular scenario, though it is still within current observational bounds. For the same $\delta$ shown before, Ref.~\cite{Kallosh:2025sji} presents $r = 0.0032$, a value almost three times larger than the one from the original case, $r = 12 \alpha / N_\text{CMB}^2 = 0.0013$.

The singular $\alpha$-attractor model is in agreement with the most recent large-scale constraints. However, CMB and large-scale structure observations probe only a narrow window of about $5$ e-folds of inflation, around the time when the largest observable scales exit the horizon. The remaining $\sim 50$ $e$-folds, which correspond to much smaller scales, are essentially unconstrained. Apart from a tensor-to-scalar ratio within reach of future B-mode experiments, the model predicts a nearly scale-invariant spectrum on all these scales, with no distinctive signature. Small scales can nonetheless be probed by other means: spectral distortions of the CMB, primordial black holes (PBHs) and scalar-induced gravitational waves (SIGWs), the latter accessible to PTAs and to future interferometers such as LISA and ET. These probes require an enhancement of the scalar power spectrum at small scales. A simple and well-studied way to produce such an enhancement is a short phase of USR, generated by a feature in the potential~\cite{Mishra:2019pzq, Zhao:2023zbg}. We therefore add a Gaussian bump to the singular $\alpha$-attractor potential. This extends the model to a richer phenomenology that can be tested at small scales. It also lets us ask whether the agreement with large-scale data survives such a modification since the bump changes the number of $e$-folds between the exit of the CMB scales and the end of inflation.

\begin{figure}
    \centering
    \includegraphics[width=0.8\linewidth]{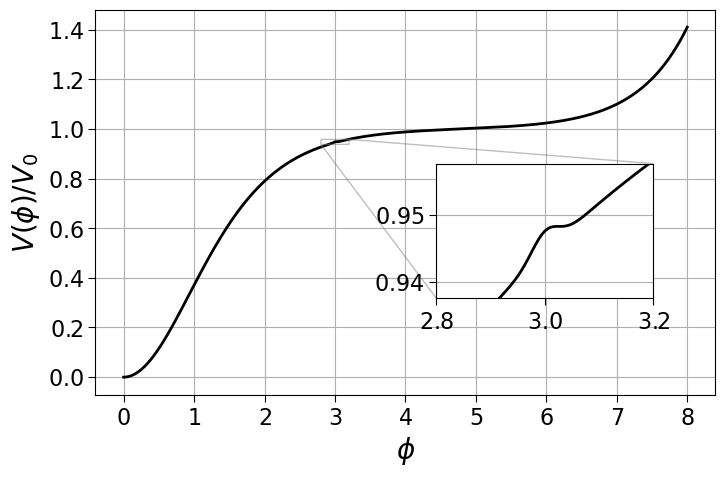}
    \caption{Rescaled scalar field potential $V(\phi)/V_0$ from \eqref{eq:potential_singular_alpha_bump_1}, with zoom on the Gaussian bump, for the baseline model outlined in Appendix \ref{sec:appendix_description}. From a dynamical point of view, the bump behaves as an inflection point, suddenly slowing down the field and starting an USR phase. This phase lasts until the inflaton starts rolling down its potential once again.}
    \label{fig:scalar_potential}
\end{figure}

While a realistic universe does not lead to a scalar field potential presenting a bump \textit{per se}, this type of modification might be a result of energy injection in the scalar potential by other fields or specific phenomena. The model we will study, therefore, has the following potential
\begin{align}
    V(\phi) = \tanh^{2}\left(\frac{\phi}{\sqrt{6 \alpha}}\right) \left(1 + A \exp\left[\frac{-(\phi - \phi_0)^2}{(2 \sigma^2)}\right]\right) + \delta \sinh^2\left(\frac{\phi}{\sqrt{6 \alpha}}\right)\,,
    \label{eq:potential_singular_alpha_bump_1}
\end{align}
where $A$ gives the amplitude of the gaussian package, $\pp$ represents its location in the scalar potential, and $\s$ is the variance. Notice that in Eq.~\ref{eq:potential_singular_alpha_bump_1} we have omitted the overall energy scale factor $V_0$ as it is always possible to fix it by requiring the amplitude of the scalar power spectrum at the CMB scale to be equal to its value measured by Planck~\cite{Planck:2018vyg}. We show the shape of the potential for a specific choice of parameters in Fig.~\ref{fig:scalar_potential}. The inflaton field starts its evolution at a large value, somewhere on the plateau, but not too close to the exponential singularity.\footnote{We require the inflaton field's initial position to be not too close to the singularity in order to be able to use the slow-roll initial condition for its velocity, $\phi'=-V_{\phi}/\sqrt{3V}$.} It then rolls down the potential until it encounters the bump. There, its velocity suddenly gets suppressed, and it enters a phase of Ultra Slow-Roll (USR). Once (and if) the field passes through the barrier, it continues back to the slow-roll dynamics until it reaches the approximate quadratic minimum of the potential and inflation ends.
\subsection{Background Evolution} \label{sec:background} 

The overall scalar field dynamics from the singular $\al$-attractor models have been described in Refs.~\cite{Linde:2017pwt, Linde:2018hmx, Kallosh:2025sji}. Here and in the following subsection, we will focus on the implications of the USR phase on the evolution of the background and the scalar perturbations, respectively. 

When the inflaton field starts rolling down the potential, it follows the slow-roll attractor. During this phase, the acceleration of the field is negligible, and the friction term in the Klein-Gordon equation follows the derivative of the potential with respect to the field $V_\phi$,
\begin{align}
    \phi'' + 3 H \phi' + V_\phi = 0 \overset{\text{SR}}{\implies} 3H^2\phi'\simeq - V_\phi\,,
\end{align}
where a prime denotes the derivative with respect to the number of e-folds $N\equiv \int H(t) dt$.
In this regime, the energy density is dominated by the inflaton potential; hence, the Friedmann equation reads 
\begin{align} 
    H^2 &= \frac{1}{3m_P^2} \lp V + \frac{1}{2} H^2\phi'^2 \rp \overset{\text{SR}}{\implies} H^2 \simeq \frac{V}{3m_P^2}\,.
\end{align}
In order to describe the slow-roll dynamics, it suffices to have knowledge of the first and second Hubble slow-roll parameters given by\color{black} 
\begin{align} \label{eq:slow_roll_H_parameters}
    \epsilon_H= -\frac{H'}{H}\,, \quad \eta_H= \epsilon_H - \frac{1}{2}\frac{\epsilon_H'}{\epsilon_H}\,,
\end{align}
since they can be related to the velocity and acceleration of the field, respectively. 

Once the scalar field approaches the Gaussian bump, it exits the attractor and enters the USR phase. As the potential becomes extremely flat, $V_\phi\approx0$, the velocity of the field drops, and the friction term in the Klein-Gordon equation switches and locks with the acceleration of the field
\begin{align}
    \phi'' + 3 H \phi' + V_\phi = 0 \overset{\text{USR}}{\implies} 3H^2\phi'\simeq - \phi''\,,
\end{align}

\begin{figure}[h!]
    \centering
    \includegraphics[width=1.0\linewidth]{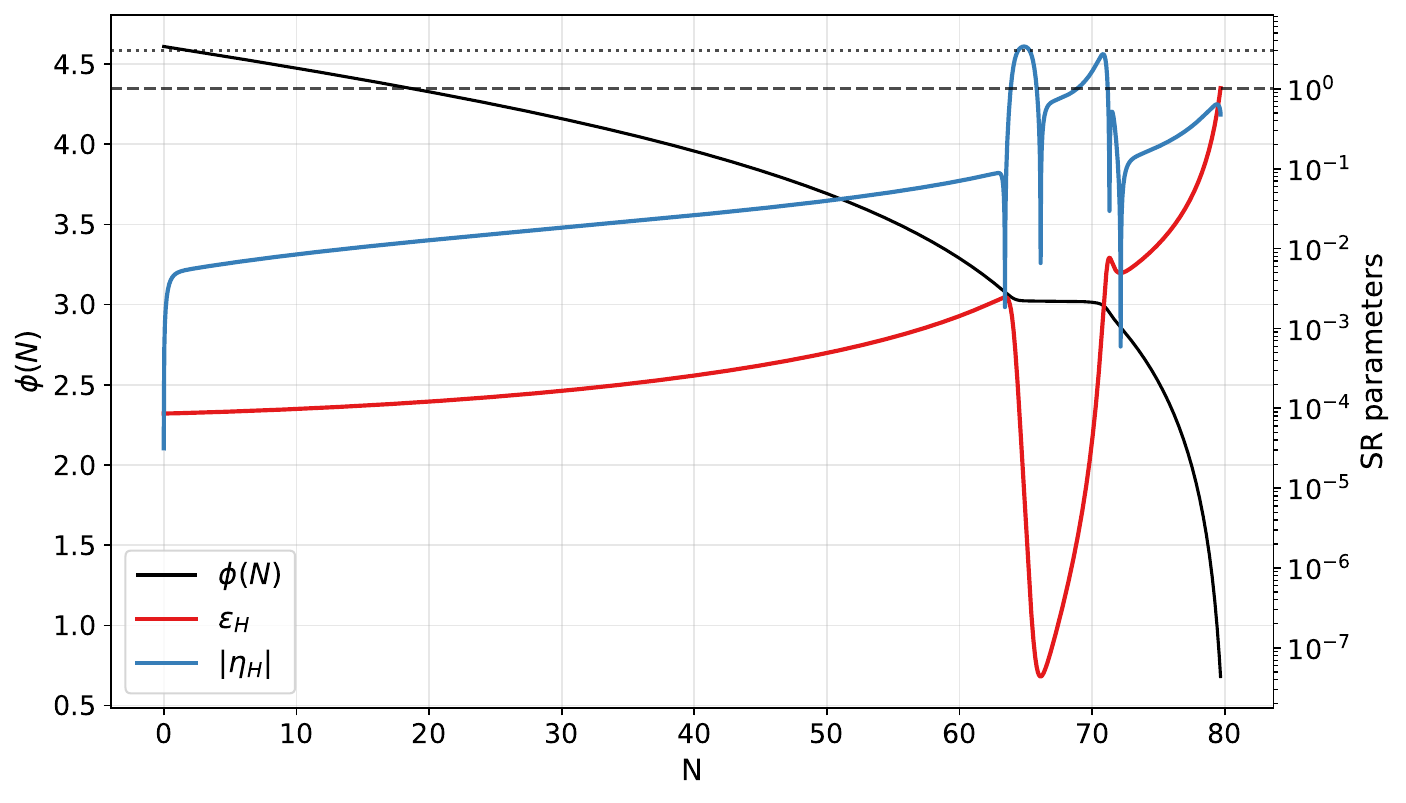}
    \caption{In the plot above, we show the results for the background evolution of the baseline model from Appendix \ref{sec:appendix_description}, as a function of the number of e-folds $N$. In black is depicted the evolution of the inflaton field $\phi$, while in red and blue are represented the evolution of the slow-roll parameters $\epsilon_H$ and $|\eta_H|$, respectively. The horizontal dashed and dotted lines show values of 1 and 3, according to the logarithmic scale on the right vertical axis. Notice how, at the correspondence of the bump in the potential, the field almost stops, $\epsilon_H$ becomes extremely small and $|\eta_H|$ grows to order unity, signalling the beginning of the USR phase.}
    \label{fig:background_alpha_base}
\end{figure}

The change in behaviour can be easily seen in Fig.~\ref{fig:background_alpha_base}, where we show the evolution of the field (in black) and of $\epsilon_H$ and $|\eta_H|$ (in red and blue, respectively) as a function of the number of e-folds $N$, for the baseline model described in Appendix \ref{sec:appendix_description}. In particular, at the bump, the inflaton almost halts, and its velocity becomes extremely small, as does the first slow-roll parameter related to the field velocity, which reaches values of the order $\epsilon_H \sim 10^{-8}$. At the same time, the second slow-roll parameter grows, exceeding unity in absolute value  (it is common in the literature to identify the beginning of a USR phase with $|\eta_H| \gtrsim 3$~\cite{Dimopoulos:2017ged, Iacconi:2021ltm}).
Once the field passes the bump, it reenters the attractor dynamics, as $\epsilon_H$ starts to grow again. It experiences a second SR phase until it reaches the end of inflation, when $\epsilon_H \geq 1$.

\subsection{Cosmological Perturbations}
\label{sec:cosmological_perturbations}

During inflation, the inflaton quantum fluctuations are coupled to fluctuations in the metric itself, leading to cosmological perturbations of scalar (characterised by the curvature perturbation $\zeta_{\vec{k}}$ or $\mathcal{R}_k$ in Fourier space) and tensor ($h_{\vec{k}}$, which is composed of two distinct polarisation modes) nature. The statistics of the cosmological perturbations are determined, at first order, by the two point correlation function $\langle \zeta_{\vec{k_1}} \zeta_{\vec{k_2}} \rangle$, and at second and $n^{th}$-order by $\langle \zeta_{\vec{k_1}} \zeta_{\vec{k_2}} \zeta_{\vec{k_3}} \rangle$ and $\langle \zeta_{\vec{k_1}} \zeta_{\vec{k_2}} \cdots \zeta_{\vec{k_n}} \rangle$, respectively. The power spectrum $P_{\zeta}(k)$ is defined from the two-point correlation function as
\begin{align}
    \langle \zeta_{\vec{k_1}} \zeta_{\vec{k_2}} \rangle \equiv \lp 2 \pi \rp^3 \delta^3 \lp \vec{k_1} + \vec{k_2}\rp P_{\zeta}(k)\,.
\end{align}
For a single-field, slow-roll inflationary model, it can be expressed in terms of the Hubble rate $H$ and the first slow-roll parameter $\epsilon_H$, evaluated at the horizon crossing
\begin{align}
    P_{\zeta}(k)= \frac{H^2}{8\pi^2\epsilon_H}\Biggr|_{k=aH}\,.
    \label{eq:Pz_H}
\end{align}
Since the Hubble rate and $\epsilon_H$ vary slowly throughout the slow-roll evolution, and perturbations are frozen outside the horizon, the resulting power spectrum at the end of inflation is almost scale-invariant. 

This does not apply when a phase of USR occurs. By inspecting Eq.~\ref{eq:Pz_H}, even though it is only approximate during the USR period, it is already clear that as $\epsilon_H$ drastically drops, the power spectrum gets rapidly amplified. In a more consistent way, we can look at the linear equation of motion for the curvature perturbations $\mathcal{R}_k$~\cite{Li:2026vrn},
\begin{align}
    \ddot{\mathcal{R}_k} + (3+\eta)H\dot{\mathcal{R}_k}+\frac{k^2}{a^2}\mathcal{R}_k=0\,,
\end{align}
where here a dot represents the derivative with respect to cosmic time and $\eta=\dot{\epsilon}/(\epsilon H)$ is the second Hubble-flow parameter. When we enter a phase of USR (represented by the equivalent condition $|\eta|>6$ \cite{Iacconi:2021ltm}), the Hubble friction term $(3+\eta)H$ becomes negative, and the above equation allows for a growing mode solution, which in turn leads to an enhancement of the power spectrum for the scale $k$ that exited the horizon near or during the USR phase. This can be seen for the baseline model in Fig.~\ref{fig:Pz_fNL_configurations_baseline.pdf} (with $\pzeta$ in dashed black), where only the scales that exit the horizon while the scalar field is crossing the Gaussian bump experience a large amplification. A longer duration of the USR phase will imply more scales that get amplified and an overall higher peak in the power spectrum.

\subsubsection*{Non-Gaussian contributions}

The deviation from a Gaussian distribution of the perturbations is described by the higher-order correlators, starting from the bispectrum $B_{\zeta}$, which is the Fourier transform of the three-point correlation function (see Refs.~\cite{Bartolo:2004if,Komatsu:2010hc,Renaux-Petel:2015bja} for more details on the types and origins of primordial non-Gaussianities)
.
\begin{align}
    \langle \zeta_{\vec{k_1}} \zeta_{\vec{k_2}} \zeta_{\vec{k_3}} \rangle \equiv \lp 2 \pi \rp^3 \delta^3 \lp \vec{k_1} + \vec{k_2} + \vec{k_3}\rp B_{\zeta}(\vec{k_1}, \vec{k_2}, \vec{k_3})
    \label{eq:B_correlator}
\end{align}
From the bispectrum, we can extract the magnitude of the primordial non-Gaussianities, encoded in the parameter $f_{\text{NL}}$
\begin{align}
    \fnl(k_1, k_2, k_3)= -\frac{5}{6} \frac{B_\zeta(k_1, k_2, k_3)}{\calP_{\zeta}(k_1)\calP_{\zeta}(k_2) + \calP_{\zeta}(k_2)\calP_{\zeta}(k_3) + \calP_{\zeta}(k_3)\calP_{\zeta}(k_1)}\,.
    \label{eq:fNL_def}
\end{align}

On the other hand, the dependence of non-Gaussianities on the shape (equilateral, squeezed, orthogonal, and so on) is described by the reduced bispectrum $Q=-\frac{6}{5}f_\text{NL}$ and is related to the physical process that produced the non-Gaussian part of the spectrum. Alternatively, one can introduce the non-Gaussianity parameter $f_\text{NL}$ as a non-linear correction to the Gaussian comoving curvature perturbation $\mathcal{R}$~\cite{Wands:2010af, Ragavendra:2021qdu}
\begin{align}\label{eq:fNL_local}
    \mathcal{R}(\vec{x}, \tau) = \mathcal{R}^{\textbf{G}}(\vec{x}, \tau) - \frac{3}{5} \fnlo \lc \mathcal{R}^{\textbf{G}}(\vec{x}, \tau) \rc^2\,.
\end{align}
In the above definition, the parameter $f_\text{NL}$ is of the local type, which is independent of the shape of the triangle under consideration. This is not always true, since $\fnl$ can, in general, depend on the values of the three momenta $k_1$, $k_2$, and $k_3$, as is the case for our model.
\begin{figure}
    \centering
    \includegraphics[width=1.0\linewidth]{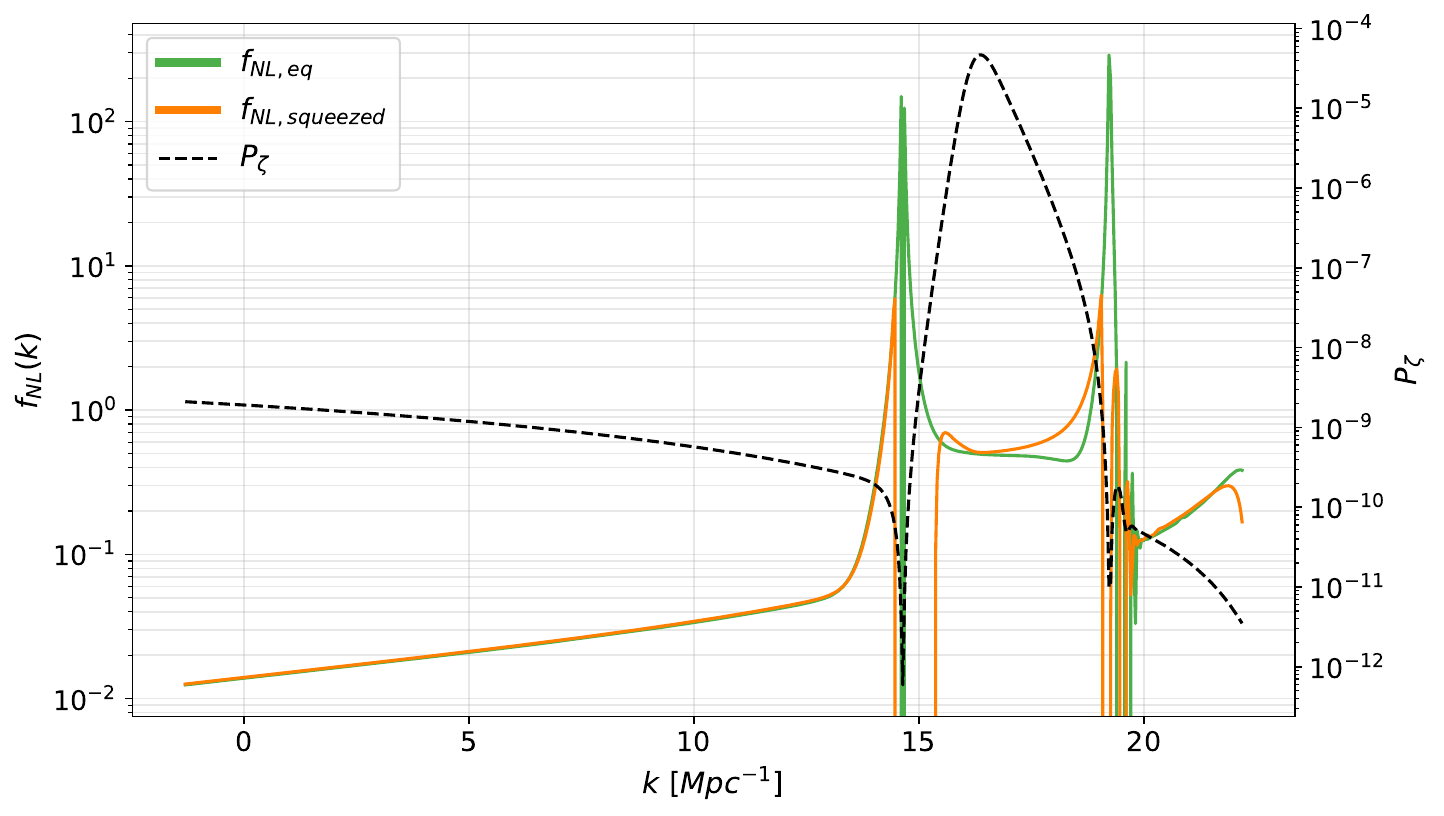}
    \caption{Primordial Power Spectrum (in black)  and reduced bispectrum $f_\text{NL}$ for the equilateral (in green) and squeezed (in orange) configurations, for the baseline model of Appendix \ref{sec:appendix_description}, with $\Delta N_\text{CMB}=55$.}
    \label{fig:Pz_fNL_configurations_baseline.pdf}
\end{figure}

In Fig.~\ref{fig:Pz_fNL_configurations_baseline.pdf}, we show the value of $\fnl$ for the equilateral and squeezed configurations, superimposed with the power spectrum. The computation was performed for the baseline model presented in Appendix \ref{sec:appendix_description}, using the numerical implementation of the transport approach called \textit{multi-point propagators} (MPP). This method is contained in the Python package \texttt{PyTransport 3.0}, the same one that we use throughout this work to compute the evolution of the background and the power spectrum. This choice was made since, as mentioned in \cite{Costantini:2025tek}, the MPP method is reported to perform better when computing the bispectrum for models that present an USR phase. The original transport method implemented by \texttt{PyTransport} systematically overestimates the value of $B(k_1,k_2,k_3)$, as it fails to precisely track the decay of the three-point correlator at super-horizon scales.
 
In order to fix different triangle shapes for the momenta entering the bispectrum, we use the following $\alpha - \beta$ parametrisation
\begin{align}
    \label{eq:alpha and beta def}
k_1=k_t\frac{(1-\beta)}{2}, \quad k_2=k_t\frac{(1+ \alpha +\beta)}{4}, \quad k_3=k_t\frac{(1-\alpha+\beta)}{4} \;,
\end{align}
where $k_t=k_1+k_2+k_3$ is the overall scale and corresponds to the wavenumber shown on the x-axis of Fig.~\ref{fig:Pz_fNL_configurations_baseline.pdf}.
In particular, the equilateral configuration corresponds to $\alpha=0$ and $\beta=1/3$, while the squeezed configuration has $\alpha = 0.1$ and $\beta = 0.9$ (corresponding to a maximum squeezing of $k_1/k_2=0.1$). 

Fig.~\ref{fig:Pz_fNL_configurations_baseline.pdf} shows that $\fnl$ is approximately local at the scales near the peak of the power spectrum when the field is passing through the Gaussian bump of the potential. Similarly, it slowly grows as a function of $k$ during the first slow-roll period, with a value of $\mathcal{O}(10^{-2})$ at the CMB scale. There are two specific scales
that exited the horizon near the beginning and the end of the USR phase, where $\fnl$ experiences two sudden spikes, reaching a maximum of $\mathcal{O}(10^{2})$, depending on the configuration. Such large values could be related to the fact that at those scales the power spectrum presents a dip, hence artificially enhancing the value of $\fnl$ (see Eq.~\ref{eq:fNL_def})~\cite{Ragavendra:2021qdu}. At the same scales, there are several oscillations and discontinuities, especially for the squeezed configuration. Since we have found that the total bispectrum $ B (k_1, k_2, k_3) $ also presents a similar behaviour at the same scales, we conclude that these are physical properties rather than numerical artefacts, related to the fact that all correlation functions are null or approach zero near the transitions between SR-USR-SR (as has been pointed out, for example, in~\cite{Goswami:2010qu, Balaji:2022zur}).
While we have shown the behaviour of $\fnl$ only for an exemplary model and for two specific triangle configurations, similar results have been found for all the models that have been studied and for other triangular shapes. This implies that $\fnl$ is always within the observational constraints at the CMB scale \cite{Planck:2019kim} and does not heavily constrain the parameter space. 

Finally, the non-Gaussianities from the cosmological perturbations may lead to corrections to the predictions of small-scale phenomena, such as the production of PBH \cite{Gow:2023zzp, Iovino:2025cdy} and SIGW \cite{Domenech:2021ztg, Perna:2024ehx, Perna:2026szd}, as well as effects on large scales, including possible effects on the CMB as predicted by some curvaton models~\cite{Guimaraes:2020vfd}.
We discuss this issue in detail in Secs.~\ref{sec:pbh} and~\ref{sec:gw}, where we study the production of primordial black holes and gravitational waves, respectively.

\subsection{Parameter Space}\label{sec:parameter_space}

The singular $\alpha$-attractor potential has two free parameters, $\alpha$ and $\delta$. The Gaussian bump in \eqref{eq:potential_singular_alpha_bump_1}, which we introduce phenomenologically to produce a phase of USR, adds three more: its height $A$, width $\sigma$, and position $\phi_0$. Exploring a five-dimensional parameter space is computationally expensive and, more importantly, obscures the connection between the parameters and the phenomenology of the model. This connection is particularly indirect in the presence of USR. 

For a single-field model in slow roll, the Hubble slow roll parameters defined in \eqref{eq:slow_roll_H_parameters} are related to the potential slow roll parameters
\begin{align}
    \label{eq:slow_roll_V_parameters}
    \epsilon_V= \frac{m_P^2}{2}\left(\frac{V_\phi}{V}\right)^2\,, \qquad \eta_V=m_P^2\,\frac{V_{\phi\phi}}{V}\,,
\end{align}
through $\epsilon_H\simeq\epsilon_V$ and $\eta_H\simeq 2\epsilon_V-\eta_V$. During slow roll, both the background evolution and the perturbations can therefore be read off directly from the shape of the potential. This is no longer the case during USR. There the potential gradient becomes negligible, the field obeys $\ddot\phi\simeq-3H\dot\phi$, and its evolution is set by the velocity with which it reaches the bump rather than by the local shape of the potential. The effect of each parameter on the observables must then be determined numerically.

Some authors reconstruct the inflaton potential from a prescribed function $\epsilon_H(N)$~\cite{Ragavendra:2020sop,Ragavendra:2023ret, Ragavendra:2024yfp}. Here we follow a phenomenological approach instead. We fix the total number of $e$-folds of inflation to $N_\text{tot}=80$ and the number of $e$-folds between the horizon exit of the CMB pivot scale and the end of inflation to $N_\text{CMB}=55$. We then vary each parameter independently and study its effect on the background evolution and on the scalar power spectrum. The analysis is detailed in Appendix~\ref{sec:appendix_description}, and its results are summarised in Table~\ref{tab:summary}.

\begin{table}[htbp]
    \centering
    \renewcommand{\arraystretch}{1.3}
    \setlength{\tabcolsep}{10pt}
    \begin{tabular}{|c|c|c|}
        \hline
        \textbf{Parameter increased} & \textbf{USR duration} & \textbf{Amplification of $\mathcal{P}_\zeta$} \\
        \hline\hline
        $\alpha$  & Shorter & Smaller \\
        \hline
        $\delta$  & Shorter & Smaller \\
        \hline
        $\phi_0$  & Longer  & Larger  \\
        \hline\hline
        $A$       & Longer  & Larger  \\
        \hline
        $\sigma$  & Shorter & Smaller \\
        \hline
    \end{tabular}
    \caption{Effect of increasing each free parameter of \eqref{eq:potential_singular_alpha_bump_1} individually, with the others held fixed, on the duration of the USR phase and on the amplification of the scalar power spectrum. The upper block contains the parameters that set the shape of the potential and the position of the bump; the lower block contains those that control the dynamics on the bump.}
    \label{tab:summary}
\end{table}

The parameters fall into two groups. The parameters $\alpha$, $\delta$ and $\phi_0$ encode the geometry of the potential and the position of the bump, and therefore determine the velocity of the field when it reaches the bump. The pair $(A,\sigma)$ instead controls the dynamics during the USR phase, i.e., how long the field lingers on the bump.

For the phenomenology we are interested in, namely the height and the position of the peak of the power spectrum, the parameters within each of the pairs $(\phi_0,\alpha)$ and $(A,\sigma)$ are partially degenerate. As Table~\ref{tab:summary} shows, the two parameters of each pair act in opposite directions, so a change in one can be largely compensated by a change in the other. We use this to restrict our analysis to a three-parameter family of models.\footnote{This is a phenomenological choice. We do not claim that the reduced family is equivalent to the full five-parameter model, but that it captures the regime relevant for this work.}

The family is defined as follows. Keeping the remaining parameters and $N_\text{tot}$ fixed, we determine for each value of $\alpha$ the largest bump position $\phi_{0,\text{max}}(\alpha)$ for which the field still crosses the bump. This position gives the longest USR phase and the largest amplification of the power spectrum. We then repeat the procedure for the bump: for each width $\sigma$, keeping $\alpha$, $\delta$ and $\phi_0$ fixed, we determine the height $A$ that maximises the amplification. For $\alpha\in[1/3,\,1]$ and $\sigma\in[10^{-3},\,0.06]$, the resulting relations are well approximated by
\begin{align}
    \label{eq:parameter_relations}
    \phi_0 = 5\,\alpha^{0.4}\,, \qquad \sigma = 10\,A\,,
\end{align}
as described in Appendix~\ref{sec:appendix_relations}. These relations select, for each geometry of the potential, the configuration of the bump with the strongest enhancement, which is the regime relevant for primordial black holes (PBHs) and scalar-induced gravitational waves (SIGWs). We are left with three parameters, $\alpha$, $\delta$ and $A$, that control the three main features of the power spectrum, namely, the spectral index at CMB scales, the shape and peak of the bump at small scales.

We compute the background evolution and the power spectrum for $130{,}000$ realisations of this three-parameter model, with $\alpha\in[1/3,\,1]$, $A\in[1.4\times10^{-3},\,4.0\times10^{-3}]$ and $\delta\in[10^{-6},\,10^{-4}]$. Only about $5{,}700$ of them reach the end of inflation. For large values of $\alpha$ or $A$, the field cannot cross the Gaussian bump. Either it reaches the bump with too small a velocity (large $\alpha$), or the bump is too high for the field to overcome it (large $A$). In both cases, the field remains trapped between the bump and the steep rise of the potential at large $\phi$, and inflation never ends. This excludes most of the parameter space.

\begin{figure}
    \centering
    \includegraphics[width=0.8\linewidth]{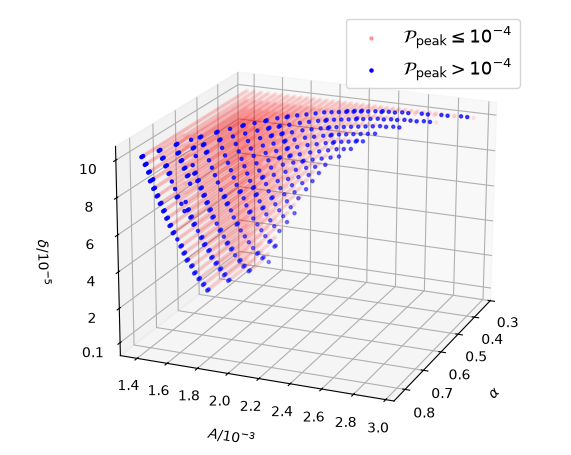}
    \caption{Models selected in the parameter space. The points shown represent models for which the evolution ended up correctly at the end of inflation, with the field being able to pass over the bump and reach the minimum of the potential. Among these models, we depict in blue those whose power spectrum peak is larger than $10^{-4}$. We will focus on them throughout the paper.}
    \label{fig:Parameter_Pz_peak}
\end{figure}

We further restrict the analysis to models whose power spectrum peaks above $\mathcal{P}_\zeta^\text{peak}=10^{-4}$, which leaves $366$ of the initial $130{,}000$ realisations (Fig.~\ref{fig:Parameter_Pz_peak}). This choice is phenomenological. We are interested in computing the present abundance of PBHs and assessing whether the SIGW signal is detectable by future experiments. Both require a sufficiently large power spectrum at small scales, so we focus on the region of parameter space where it is produced.

Given this selection, it is not surprising that the selected models lie in a thin layer at the boundary of the allowed region, as shown in Fig.~\ref{fig:Parameter_Pz_peak}. Most of the parameter space (the empty region in the figure) is not viable, because inflation never ends there. Larger values of $\delta$ steepen the plateau and increase the velocity of the field, but if $\alpha$ or $A$ are too large, the inflaton cannot overcome the bump and turns back. Conversely, if $\alpha$ and $A$ are too small, the field crosses the bump quickly, the USR phase lasts only a few $e$-folds, and the power spectrum is not appreciably amplified (red points in the figure). The $366$ selected models (blue points) lie between these two regimes: the field still reaches the minimum of the potential, but the USR phase is long enough to change the predictions of the original singular $\alpha$-attractor model appreciably.

\subsection{CMB horizon crossing and reheating}
\label{sec:reheating}

Before computing the power spectrum and applying the large-scale constraints, we must take into account how reheating affects the moment at which scales exit the horizon. In particular, the number of $e$-folds before the end of inflation at which the CMB pivot scale exits the horizon, $\Delta N_\text{CMB}$, depends on the duration of reheating. By reheating, we mean the period, still poorly understood, between the end of inflation and the onset of radiation domination. We model it as a phase with a constant equation of state $w$, lasting
\begin{align}
    \label{eq:duration_reheating}
    \Delta \tilde{N}_\text{rh} = \frac{1}{3(1+w)}\ln\left(\frac{\rho_\text{end}}{\rho_\text{th}}\right)
\end{align}
$e$-folds,\footnote{Equation~\eqref{eq:duration_reheating} assumes a perturbative reheating phase. Non-perturbative mechanisms may also operate at the end of inflation (see, e.g., the lecture notes~\cite{Lozanov:2019jxc}), but we do not consider them in this work.}
where $\rho_\text{end}$ is the energy density at the end of inflation and $\rho_\text{th}$ the energy density at the end of reheating, when the Universe thermalises. The duration of reheating then shifts $\Delta N_\text{CMB}$ according to~\cite{Planck:2018jri}
\begin{align}
    \label{eq:duration_CMB}
    \Delta N_\text{CMB} = 61.02 +\frac{1}{4}\ln\left(\frac{V_\text{CMB}^2}{\rho_\text{end}}\right) - \frac{1-3w}{4}\,\Delta \tilde{N}_\text{rh}\,,
\end{align}
where $V_\text{CMB}$ is the potential when the pivot scale exits the horizon.

For a given model, a different $\Delta N_\text{CMB}$ means that the large-scale constraints apply to a different part of the power spectrum, which may change the constraints on the parameter space. To check whether this is the case, we assume a matter-dominated reheating phase, $w=0$, and require $\rho_\text{th}\geq(1\,\text{TeV})^4$, so that the temperature after reheating is high enough for baryogenesis~\cite{Mukhanov:2005sc}. For each of the $366$ selected models, we then compute the maximum and minimum values of $\Delta N_\text{CMB}$. Since $1-3w>0$ for $w=0$, a longer reheating phase reduces $\Delta N_\text{CMB}$. The maximum therefore corresponds to instantaneous reheating, $\Delta\tilde N_\text{rh}=0$, and the minimum to the longest reheating phase allowed, obtained from Eq.~\eqref{eq:duration_reheating} with $w=0$ and $\rho_\text{th}=(1\,\text{TeV})^4$:
\begin{align}
    \label{eq:duration_reheating_max}
    \Delta \tilde{N}_\text{rh,max} = \frac{1}{3} \ln\left(\frac{\rho_\text{end}}{(1\,\text{TeV})^4}\right).
\end{align}
In both cases, Eq.~\eqref{eq:duration_CMB} is solved iteratively, since $V_\text{CMB}$ itself depends on $\Delta N_\text{CMB}$. For the $366$ selected models, we find $\Delta N_\text{CMB,max}\in[58.438,\,58.699]$ for instantaneous reheating and $\Delta N_\text{CMB,min}\in[47.217,\,47.474]$ for the longest reheating phase. The models that end inflation but whose peak lies below $10^{-4}$ give similar ranges.\footnote{For these models, we find $\Delta N_\text{CMB,max}\in[58.159,\,58.766]$ and $\Delta N_\text{CMB,min}\in[47.033,\,47.463]$.} These ranges are narrow because the Gaussian bump does not affect the dynamics when the CMB pivot scale exits the horizon, which is still standard single-field slow roll. Likewise, varying $\alpha$ and $\delta$ within the ranges considered changes $V_\text{CMB}$ and $\rho_\text{end}$ too little to shift $\Delta N_\text{CMB}$ appreciably.

Since all models share essentially the same allowed range of $\Delta N_\text{CMB}$, we can choose common values within it and study how shorter and longer reheating phases affect both the large-scale constraints and the small-scale phenomenology. In particular, the value $\Delta N_\text{CMB}=55$ adopted in Sec.~\ref{sec:parameter_space} lies within this range.

\section{Large-scale constraints}\label{sec:large_scale}

\subsection{CMB constraints}\label{sec:cmb_constraints}

The primordial scalar power spectrum $\pzeta(k)$ is constrained at large scales by the most recent CMB experiments, such as Planck \cite{Planck:2018jri}, ACT \cite{ACT:2025tim}, and SPT \cite{SPT-3G:2025bzu}. It is usually parameterised as a polynomial function in the form
\begin{equation}
    \pzeta (k) = A_s \, \lp \frac{k}{k_{\mathrm{CMB}}} \rp^{n_s - 1 + \frac{\alpha_s}{2} \ln \lp k/k_{\mathrm{CMB}} \rp}, \label{eq:Pz_formula}
\end{equation}
where $A_s$, $n_s$, and $\alpha_s$ are, respectively, the amplitude, tilt, and running. Equivalently, we can define the tilt and running as
\begin{align}
n_s - 1 \equiv \left. \frac{\dd \ln \pzeta}{\dd \ln k 
}
\right|_{k = k_{\mathrm{CMB}}} 
\qquad ,\qquad 
\alpha_s \equiv \left. \frac{\dd^2 \ln \pzeta}{\dd \ln k^2 
} \right|_{k = k_{\mathrm{CMB}}}
\end{align}
with the scale dependence taken with respect to a pivot scale set at $k_{\mathrm{CMB}} = 0.05 \, \textrm{Mpc}^{-1}$. These expressions make it easier to compare the predictions for $n_s$ and $\alpha_s$ with their observed values, and to constrain the parameter space. In particular, we use the latest Planck + ACT + DESI DR 2 results for $n_s$ and $\alpha_s$~\cite{AtacamaCosmologyTelescope:2025blo, AtacamaCosmologyTelescope:2025nti}
\begin{align}
\label{eq: LCDM+r+alpha_s constraints}
n_s =  0.9752 \pm 0.0030 
\quad , \quad \alpha_s = 0.0062 \pm  0.0052 \qquad (68\%) \; \text{C.L.} \;.
\end{align}
%
Non-singular $\al$-attractor models present universal predictions for large-scale observables. Independently of the scalar potential shape, i.e., the values of the parameters chosen, both $n_s$ and $\al_s$ are well-known functions of $\dncmb$: $n_s = 1 - 2/\dncmb$ and $\al_s = (n_s - 1)^2/2$. This results from the large-field plateau of the canonical potential. However, this is not the case for the singular scenario \cite{Kallosh:2025sji}, where a polynomial or exponential growth of the canonical potential is present at large field values (see Fig. \ref{fig:scalar_potential}). Consequently, the plateau has a finite length on $\phi$ and is generally steeper. This difference allows for larger $n_s$ values in accordance with those detected by the ACT collaboration \cite{ACT:2025tim, Kallosh:2025sji} for the same range of $\dncmb \in (50, 60)$ used in the non-singular case.

During inflation, tensor perturbations are generated together with the scalar ones as quantum fluctuations and are then stretched to super-horizon scales. Their amplitude, however, is much smaller than that of the scalar perturbations, and their power spectrum, ${\cal P}_h$, has not been detected so far. The primordial tensor power spectrum is usually expressed relative to $\pzeta$ through the tensor-to-scalar ratio, evaluated at the CMB pivot scale,
\begin{align}
    \label{eq:r_definition}
    r \equiv \frac{{\cal P}_h}{\pzeta} = \frac{A_t}{A_s}
\end{align}
which is currently bounded by $r<0.038$ at $95\%$ C.L. from the most recent combination of Planck, ACT, DESI DR1 and BICEP/Keck data with BAO \cite{AtacamaCosmologyTelescope:2025nti}. As for the spectral index $n_s$ and its running $\alpha_s$, standard (non-singular) $\al$-attractor models make a universal prediction for the tensor-to-scalar ratio,
\begin{align}
    \label{eq:r_attractor}
    r \simeq \frac{12\,\al}{\Delta N_\text{CMB}^2}\,,
\end{align}
which does not hold for the singular models considered here.

As discussed at the end of Sec.~\ref{sec:reheating}, we choose five values of $\Delta N_\text{CMB}$ lying between the minimum and maximum values allowed for all models, $\Delta N_\text{CMB}\in\{50,\,52,\,54,\,56,\,58\}$. For each of them, we recompute the background evolution and the power spectrum, together with the bispectrum parameter $f_\text{NL}$ in the equilateral, folded and squeezed configurations through the whole evolution of the system. We obtain $n_s$ and $\alpha_s$ by fitting the numerical power spectrum with Eq.~\eqref{eq:Pz_formula} around the CMB pivot scale, in the range $0.04\leq k/\text{Mpc}^{-1}\leq 0.06$. Finally, we compute the tensor-to-scalar ratio at the pivot scale in the slow-roll approximation, $r\simeq16\,\epsilon_V$. This is justified because, as shown in Sec.~\ref{sec:reheating}, the subsequent USR phase has no effect on the dynamics at CMB scales. The results obtained show that, for a fixed $\alpha$, an increasing value of $\delta$ leads to higher $r$. Moreover, when compared to the universal prediction in \eqref{eq:r_attractor}, it appears that the singular term can bring either smaller or larger values of $r$, with a percentage difference that can reach a maximum of $85\%$. Nonetheless, the numerical results have always the same order of magnitude ($\mathcal{O}(10^{-3})$) as the analytical predictions from \eqref{eq:r_attractor}.


By comparing the results for $r$ with the latest upper bound, we found that all models have a tensor-to-scalar ratio well below this value for all values of $\Delta N_\text{CMB}$. Therefore, this observable will not contribute to constraining the parameter space. In addition, all $f_\text{NL}$ configurations exhibit the same behaviour as the baseline model (see Fig.~\ref{fig:Pz_fNL_configurations_baseline.pdf} and the discussion in the second part of Section \ref{sec:cosmological_perturbations}). In particular, we found $f_\text{NL,\,eq}(k_t=3k_\text{CMB})=\left[-0.0916, 2.7220\right] $ and $f_\text{NL,\,sq}(k_t=3k_\text{CMB})=\left[-0.0234, 0.1763\right] $ throughout the 366 selected models, compatible with CMB constraints~\cite{Planck:2019kim}. This is again valid for all values of $\Delta N_\text{CMB}$, so in all cases under study the reduced bispectrum will not rule out models in the parameter space. 

\begin{figure}[htbp]
    \centering
    \includegraphics[width=0.75\linewidth]{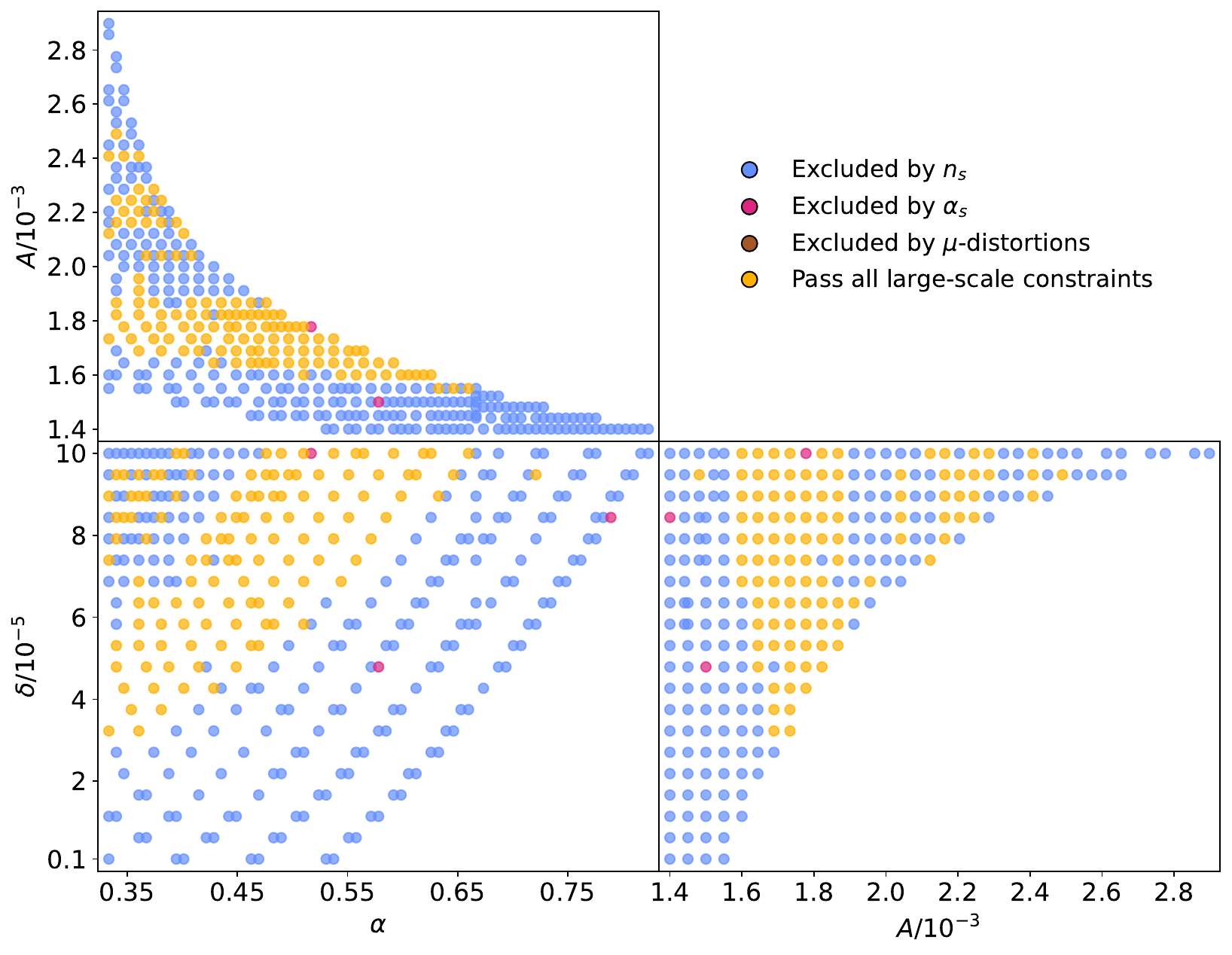}

    \vspace{\floatsep} 

    \includegraphics[width=0.75\linewidth]{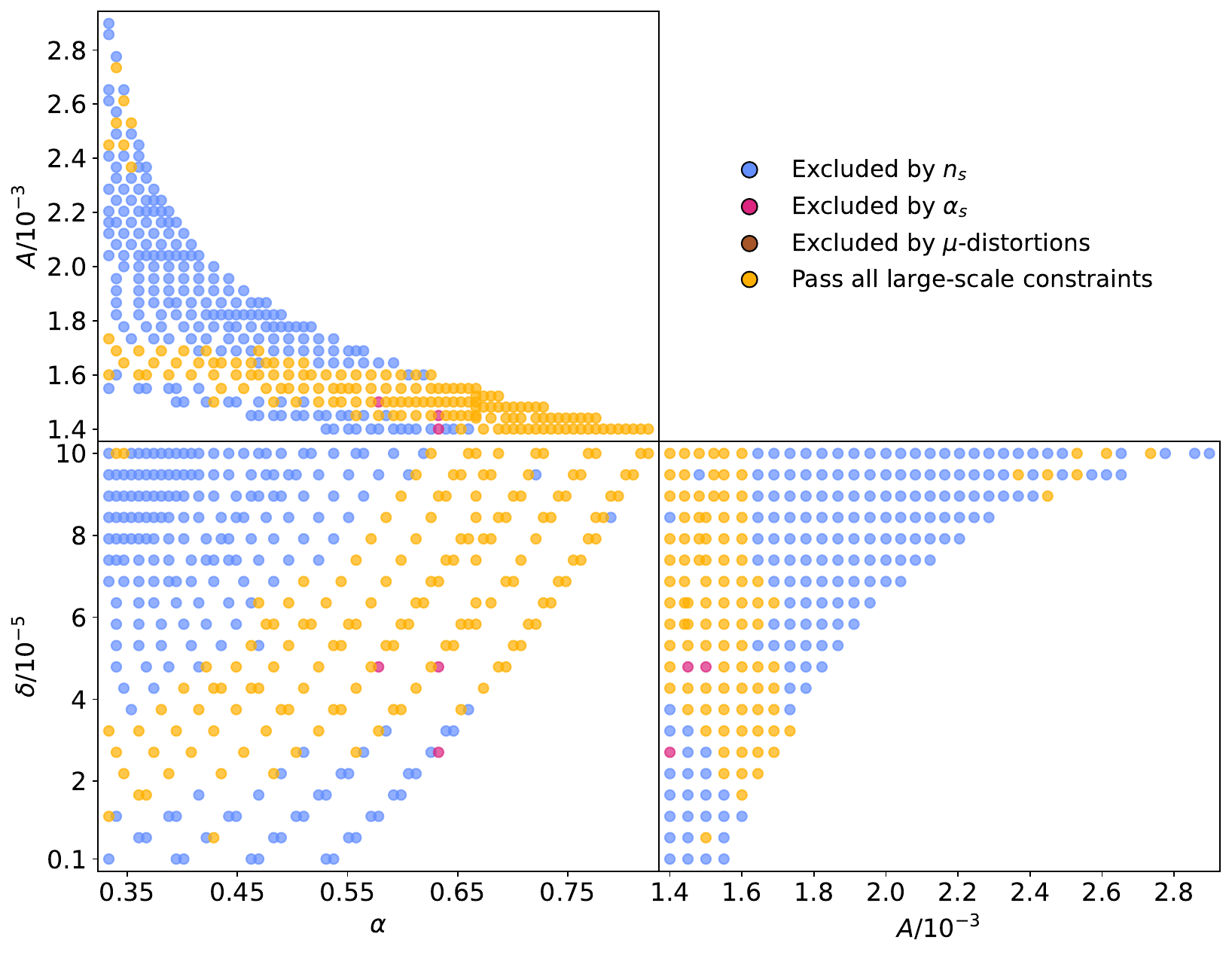}
    \caption{Projections of the 3D parameter space containing the selected models, for $\Delta N_\text{CMB}=50$ (\textit{Top}) and $\Delta N_\text{CMB}=58$ (\textit{Bottom}) . In colours are shown the models that are excluded by the constraint on $n_s$ (light blue), on $\alpha_s$ (vermilion) and on $\mu$-distortion (brown). In orange are instead the models that passed all large-scale constraints. Notice that no model, for either value of $\Delta N_\text{CMB}$, has been ruled out for violating the upper bound on $\mu$-distortion alone.}
    \label{fig:Large_scale_constraints}
\end{figure}

The scalar power spectrum and the $\mu$-distortions (see Sec.~\ref{sec:mu_distortions}), on the other hand, do restrict the parameter space. Figure \ref{fig:Large_scale_constraints} shows, for $\Delta N_\text{CMB}=50$ and $58$, the projections of the three-dimensional parameter space onto the planes $(\alpha, A)$, $(\alpha, \delta)$ and $(A, \delta)$. The constraints are applied in sequence, and the colours indicate at which step each model is excluded. Light Blue points violate the constraint on $n_s$. Vermilion points satisfy it but are excluded by their value of $\alpha_s$. Brown points satisfy both but produce too large $\mu$-distortions. Finally, orange points satisfy all the constraints.


\begin{figure}
    \centering
    
\end{figure}
\begin{figure}
    \centering
    \includegraphics[width=0.75\linewidth]{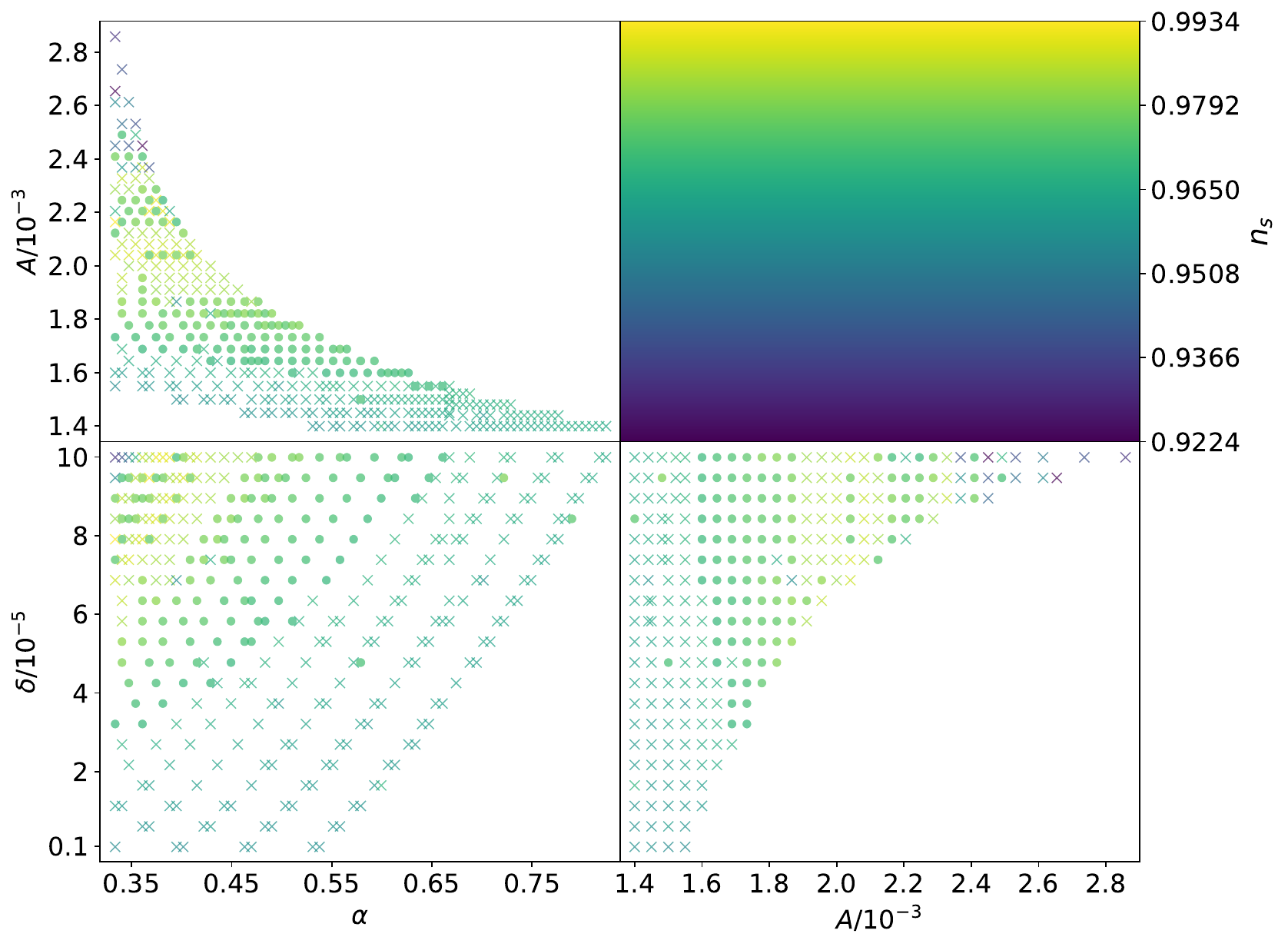}

    \vspace{\floatsep} 

    \includegraphics[width=0.75\linewidth]{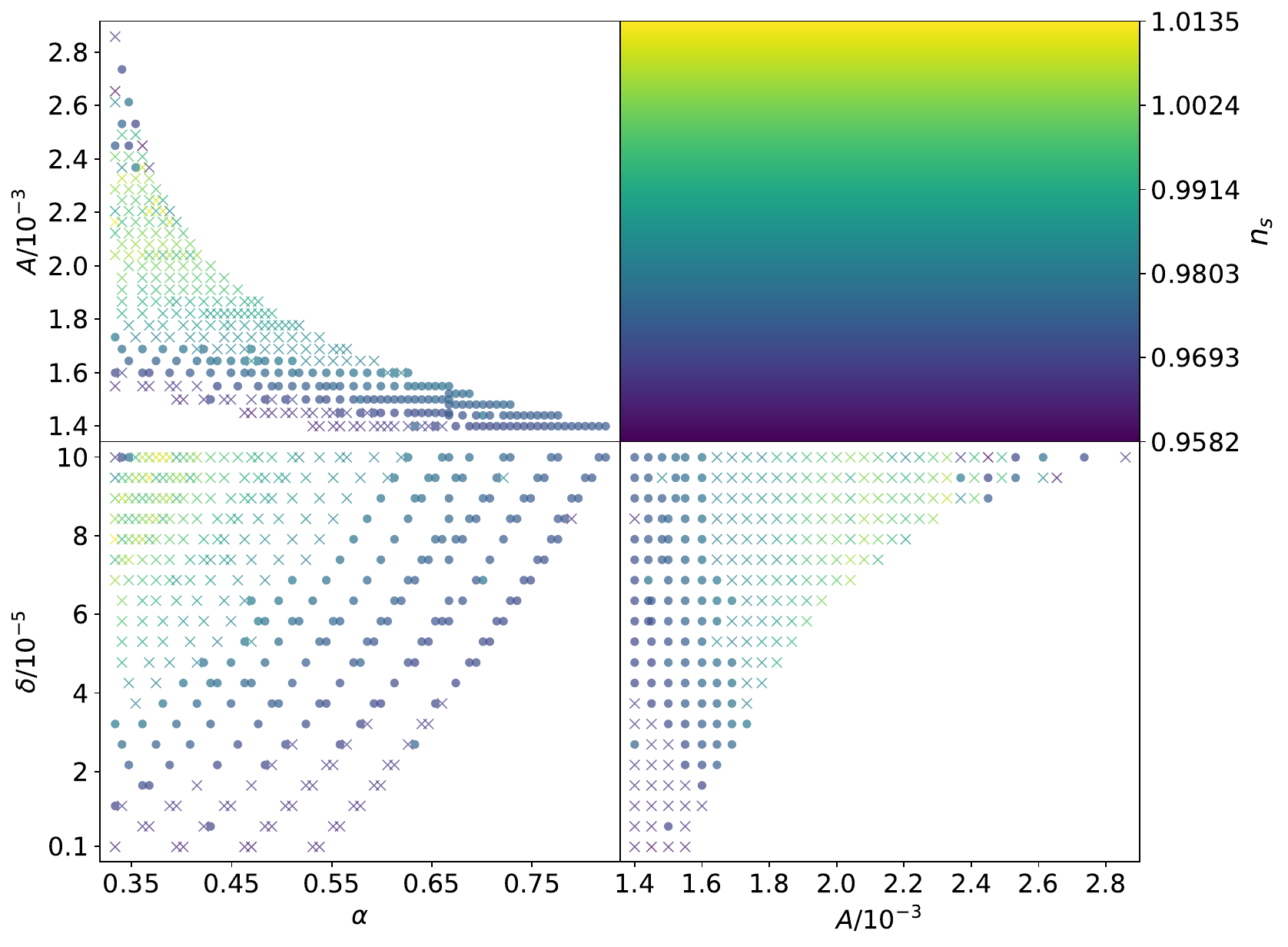}
    \caption{Projections of the 3D parameter space containing the selected models, for $\Delta N_\text{CMB}=50$ (\textit{Top}) and $\Delta N_\text{CMB}=58$ (\textit{Bottom}). The colours show the exact value of $n_s$, while the circle (cross) markers indicate which models are (are not) in agreement with the $n_s$ constraints.}
    \label{fig:ns_constraints}
    
\end{figure}

As Fig.~\ref{fig:Large_scale_constraints} shows, only $3$ models are excluded by the constraint on $\alpha_s$ alone, and $n_s$ is the observable that mainly determines whether a model is viable (similar results were found in \cite{Qin:2023lgo}). Figure~\ref{fig:ns_constraints} therefore shows, for $\Delta N_\text{CMB}=50$ and $58$, the value of $n_s$ across the same projections of the parameter space. Circles mark the models that satisfy the $n_s$ constraint and crosses those that violate it. Together, the two figures explain qualitatively why some regions of the parameter space are mostly excluded. We identify two such regions.

The first one is the region with small values of $A$. For these models, the USR phase is shorter and amplifies the power spectrum only at smaller scales. It is, therefore, the combined effect of $\alpha$ and $\delta$ that determines whether a model has a value of $n_s$ within the observational constraints or not. As can be seen in the $\al - \delta$ projection, there exists a degeneracy between these two parameters; having fixed $\Delta N_\text{CMB}$, smaller values of $\alpha$ lead to a flatter plateau, i.e. an almost scale-invariant Power Spectrum, while at the same time making the singular part of the potential become predominant for smaller field values. The $\delta$ parameter controls the scales at which the exponential growth of the potential starts, leading to a steeper potential at the CMB scales for larger values of $\delta$.

The second region that is ruled out is the one that presents small values of $\alpha$, but large values of $A$. Here lie models that have either $n_s$ too small or too close to $1$. In both cases, the increase in $A$ implies a longer period of USR, with the power spectrum amplified up to lower scales. If the CMB scale exits the horizon right before the onset of USR, the Power Spectrum will be too red since it will be close to the characteristic dip that precedes its enhancement. Alternatively, the CMB scale might exit the horizon during the USR phase, and the Power Spectrum at that scale will be blue-tilted.

Looking at the changes in the excluded regions as a function of $\Delta N_\text{CMB}$, it is clear that as $\Delta N_\text{CMB}$ increases, most of the ruled-out models become concentrated in the area with low $\alpha$ and high $\delta$, while $A$ becomes less relevant (see the bottom plots of Figures \ref{fig:Large_scale_constraints} and \ref{fig:ns_constraints}, with $\Delta N_\text{CMB}=58$). This is expected since, as we increase $\Delta N_\text{CMB}$, we push the CMB scales to larger scales and closer to the singularity, leading to larger values of $n_s$.

\subsection{CMB \texorpdfstring{$\mu$}{mu}-distortion constraints}
\label{sec:mu_distortions}

In addition to measuring the CMB anisotropies, it is possible to quantify the distortion of the CMB energy spectrum from that of a perfect black body. These distortions, produced by the injection of energy into the primordial plasma after inflation ended, allow us to constrain $\pzeta$ on scales smaller than those probed by CMB anisotropies \cite{Zeldovich:1969ff, Hu:1994bz, Chluba:2011hw, Schoneberg:2020nyg}. Here we will focus on $\mu$-distortions, which can constrain the Power Spectrum $\pzeta$ up to $k\sim 10^4\, \text{Mpc}^{-1}$. The total $\mu$-distortion induced by the scalar perturbations can be approximated by \cite{Chluba:2015bqa}
 \begin{equation}
 \label{eq:mu equation}
     \mu \approx \int_{k_\text{min}}^{\infty} \frac{\mathrm{d}k}{k} \mathcal{P}_\zeta(k) W_{\mu}(k) \;,
 \end{equation}
where the $k$-space window function has the form
 \begin{equation}
 \label{eq: mu window}
     W_{\mu}(k) \approx 2.27 \left\{\exp \left[-\left(\frac{\hat{k}}{1360}\right)^2 \Bigg/\left(1+\left(\frac{\hat{k}}{260}\right)^{0.3} + \frac{\hat{k}}{340}\right)\right] - \exp \left[-\left(\frac{\hat{k}}{32}\right)^2\right]\right\},
 \end{equation}
the normalized wavenumber is $\hat{k}=k/1\,\text{Mpc}^{-1}$ and $k_\text{min} \simeq 1 \text{Mpc}^{-1}$. Using the numerical Power Spectrum, we compute the integral in Eq. \ref{eq:mu equation} with an upper limit on $k$ that ensures the convergence of the integral. We then impose the COBE/FIRAS observational upper bound~\cite{Fixsen:1996nj}, $\mu < 9\times 10^{-5}$ ($95\%$ C.L.) on all models in our 3-dimensional parameter space. As described in the previous section, in Fig. \ref{fig:Large_scale_constraints} we colour in blue those models that have $n_s$ and $\al_s$ within the respective observational limits but were excluded because they overproduce $\mu$-distortions. The lack of blue points in the plots indicates that $\mu$-distortions are unable to further constrain the parameter space, as the only models that violate its upper bound have already been ruled out by $n_s$, independently of the value of $\Delta N_\text{CMB}$.

Now that we have identified the subspace of the parameter space that satisfies all the large-scale constraints, we can proceed and study the Power Spectrum at smaller scales. In particular, in the next sections we will focus on the phenomenological effects that the $\pzeta$ amplification can have at these scales, namely the production of Primordial Black Holes (PBH) and Scalar-Induced Gravitational Waves (SIGW).


\newpage


\section{Primordial Black Holes}
\label{sec:pbh}

When a sufficiently large primordial scalar perturbation reenters the horizon after the end of inflation, it can induce large over-densities that can ultimately collapse and give birth to a Primordial Black Hole (PBH)~\cite{Carr:1974nx}. The chances of this process happening are directly related to the probability of having large perturbations; hence, the abundance of PBHs is highly sensitive to the amplitude of the power spectrum, as well as to any non-Gaussian tail of the probability distribution function (PDF).

In this work, we will assume that the primordial Power Spectrum $\pzeta$ is Gaussian, and we will use the publicly available Python package \texttt{pbhstat} to compute the mass function of the primordial black holes $f(M)$ and the fraction of dark matter energy density contained in PBHs today
\begin{align}
    f_\text{PBH}= \frac{\Omega_\text{PBH}}{\Omega_\text{cdm}}= \int f(M)\text{d}\ln M\,.
\end{align}
Primordial black holes form when the over-density inside a patch of comoving radius $R$ is sufficiently larger than the average mass $M_H$ contained inside the horizon at re-entry during radiation-domination. In this case, the gravitational force wins over the repulsive pressure exerted by the radiation fluid, and the collapse happens. Instead of using the primordial perturbations $\zeta$ or the density contrast $\delta(t,\vec{x})$ directly, we shall follow~\cite{Harada:2015yda, Musco:2018rwt} and use the compaction function $\delta_R$ to determine whether a perturbation can generate a PBH. The compaction function can be written as
\begin{align}
    \label{non-linear compaction}
    \delta_R = \delta_{R,l} - \frac{3}{8}{\delta_{R,l}}^2 \;,
\end{align}
defined in terms of the linear compaction function $\delta_{R,l}$. In particular, the collapse will happen if the compaction function exceeds a specific threshold $\delta_R^c$. We will limit ourselves to consider a unique value of $\delta_R^c$, even though its specific value should depend on the shape of the perturbation~\cite{Germani:2018jgr, Musco:2018rwt, Young:2019osy, Musco:2020jjb}. The linear ${\delta_{R,l}}$ follows a Gaussian distribution, $P(\delta_{R,l})$, and its variance is computed from the primordial scalar Power Spectrum according to 
\begin{equation}
    \label{sigma_R^2}
    \sigma^2(R) = \int_0^\infty  \mathrm{d}\ln k \; \frac{16}{81}\, (kR)^4 \, \tilde W(kR)^2 \, \mathcal{P}_\zeta(k) \;,
\end{equation}
where $\tilde{W}$ is a smoothing window function. While $\delta _R$ and $\zeta$ are non-linearly related~\cite{Young:2019yug}, $\delta_{R,l}$ and $\zeta$ are. Hence, the choice of using the linear compaction function prevents the appearance of non-Gaussianities in the probability distribution coming from the non-linear map between $\zeta$ and $\delta_R$.
\begin{figure}
    \centering
    \includegraphics[width=0.75\linewidth]{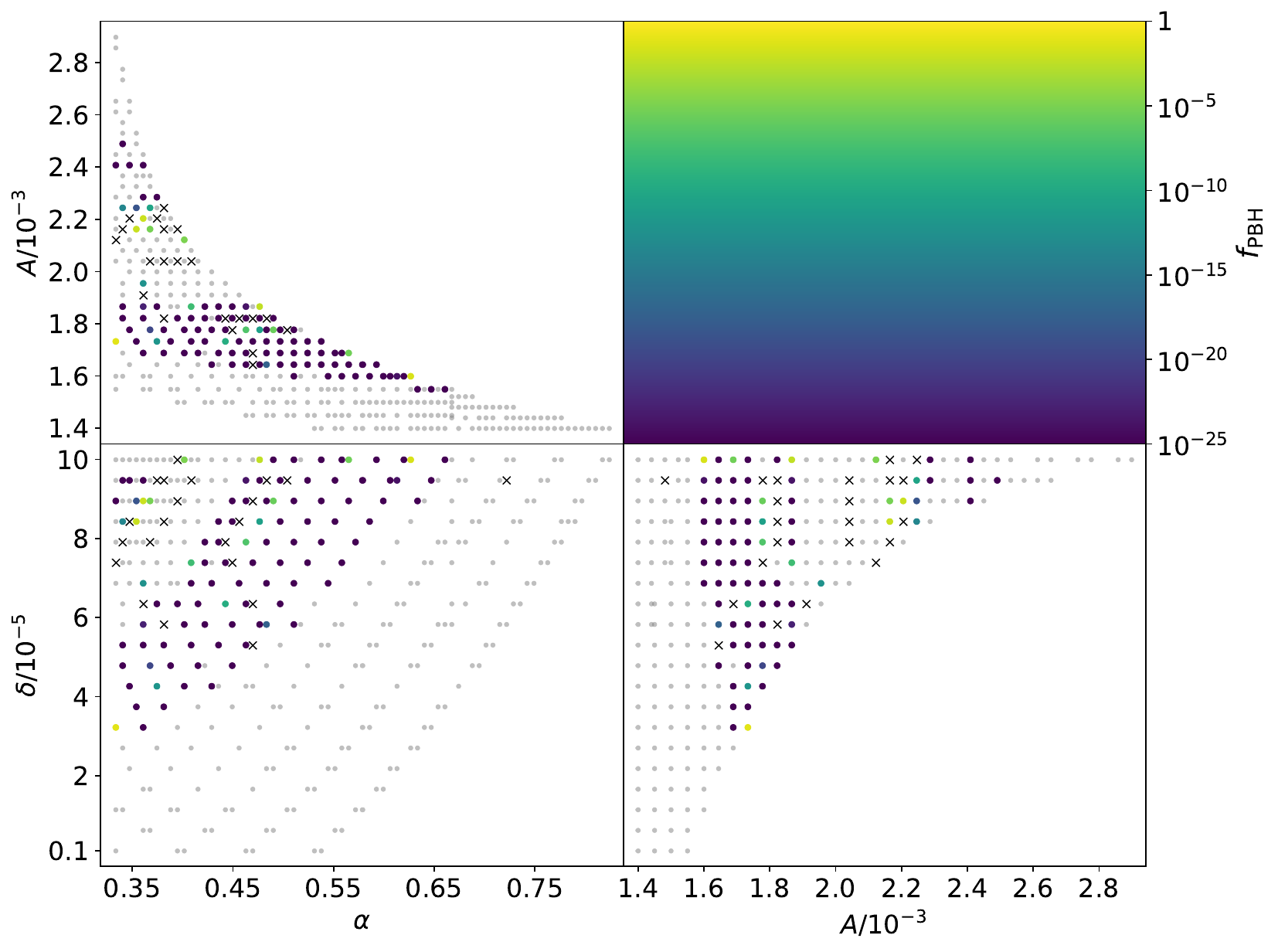}

    \vspace{\floatsep} 

    \includegraphics[width=0.75\linewidth]{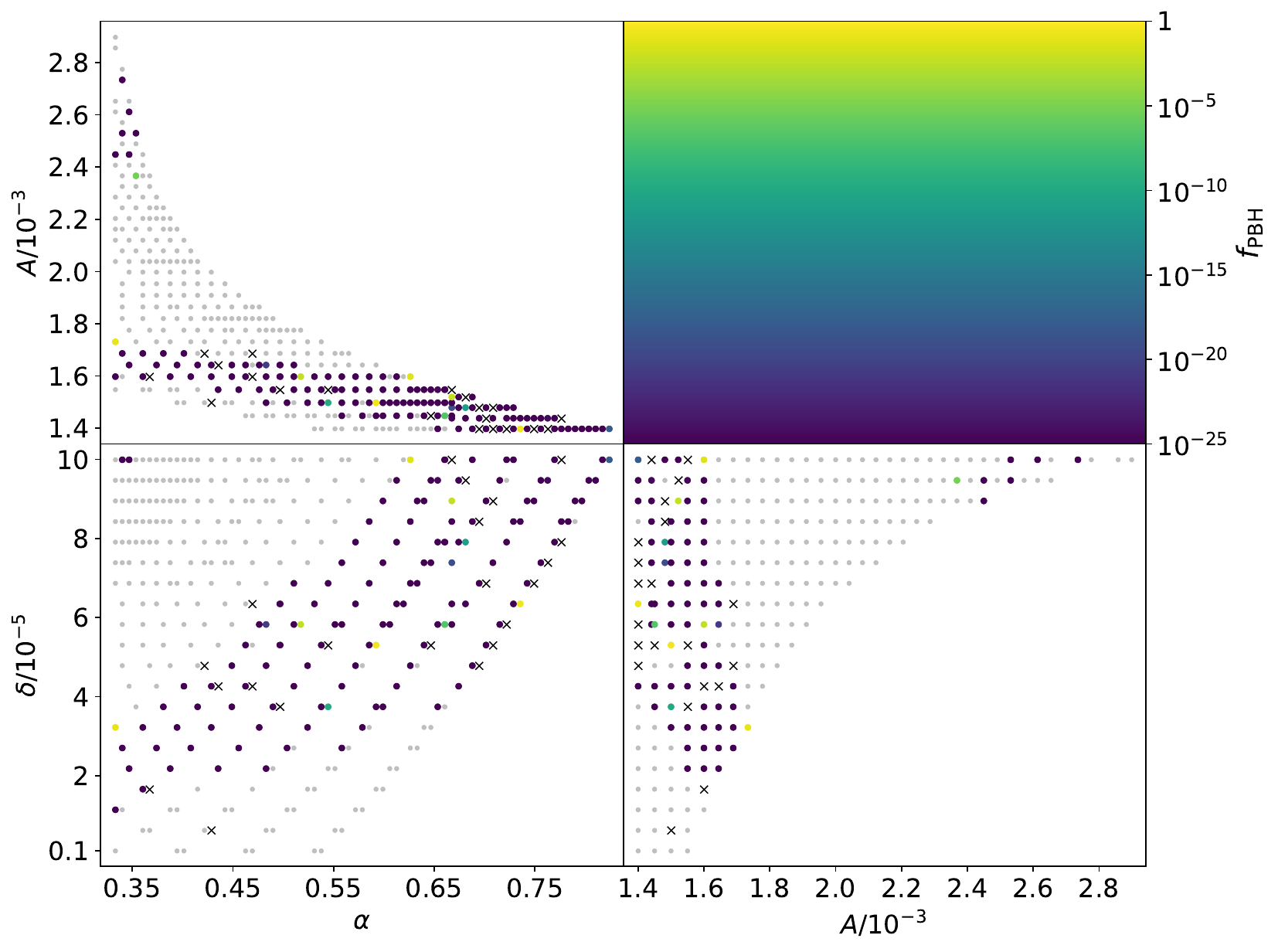}
    \caption{Projections of the 3D parameter space containing the selected models, for $\Delta N_\text{CMB}=50$ (\textit{Top}) and $\Delta N_\text{CMB}=58$ (\textit{Bottom}). In shaded grey are the models that have been excluded by the large-scale constraints. We show in the colourbar the value of $f_\text{PBH}$ of the models that do not overproduce them, while marked with a black cross are those models that have $f_\text{PBH}>1$. Notice that for most models, their value of $f_\text{PBH}$ has been projected to $10^{-25}$ in order to reduce the range of the colourbar scale and simplify the plot.}
    \label{fig:fpbh_constraints}
\end{figure}
When using \texttt{pbhstat}, we assume radiation domination, and we implement a Gaussian window function, $\tilde{W}_G(kR)=e^{(kR)^2/4}$, as well as the Press-Schechter statistic~\cite{Press:1973iz} to describe the number of collapses happening in the given region. 
The PBH abundance is then given as
\begin{equation}
\label{fPBH in practice}
    f_\text{PBH} = \frac{2}{\Omega_\text{CDM}} \int \mathrm{d}\ln R \;\frac{R_\text{eq}}{R} \, \int^\infty_{\delta_{R,l}^c} \mathrm{d}\delta_{R,l} \; \frac{M_\text{PBH}}{M_H} P(\delta_{R,l})  \;,
\end{equation} 
where $R_\text{eq}$ is the horizon size at matter-radiation equality and $\delta_{R,l}^c$ is the critical value for the linear compaction, determined using Eq.~\eqref{non-linear compaction} and the value of $\delta_R^c$. Based on~\cite{Niemeyer:1997mt}, we follow the same treatment as in~\cite {Iacconi:2024hmg} and also include the effects of critical collapse by expressing the mass of the formed PBH as
\begin{equation}
    \label{critical collapse}
    \frac{M_\text{PBH}}{M_H} = \mathcal{K}  \left(\delta_R  - \delta_R^c \right)^\gamma \;,
\end{equation}
with $\mathcal{K}=10$, $\delta_R^c=0.28$, and $\gamma=0.36$, all values compatible with our choice of window function~\cite{Young:2019osy, Young:2020xmk}. Having defined the PBH formation procedure, we compute, for each value of $\Delta N_\text{CMB}$ and for all models that passed the large-scale constraints, the fraction of PBHs that contribute to dark matter today, $f_\text{PBH}$. We impose the theoretical constraint that Primordial Black Holes cannot exceed the amount of dark matter, which amounts to $f_\text{PBH}\leq 1$. 

The distribution of the models that satisfy this constraint is presented in Fig.\,\ref{fig:fpbh_constraints}, with $\Delta N_\text{CMB}=50$ on top and $\Delta N_\text{CMB}=58$ on the bottom. In particular, we are plotting the models that were previously excluded by the large-scale constraints as grey shaded points, while the values of $f_\text{PBH}$ for the models that respect the corresponding constraint are depicted in colour. Finally, the models that overproduce Primordial Black Holes and are therefore ruled out are shown as black crosses. As we can see, for both values of $\Delta N_\text{CMB}$, the majority of the models have a really small value of $f_\text{PBH}$ (notice that many models produced a fraction of PBH effectively equal to zero, and we have projected their value of $f_\text{PBH}$ to $10^{-25}$ in order to make the plot more eye-friendly). There are nonetheless some exceptions, with a few models producing enough PBH to constitute a considerable amount of today's dark matter. Around twenty models are excluded by the constraint $f_\text{PBH}\leq1$, for both $\Delta N_\text{CMB}=50$ and $\Delta N_\text{CMB}=58$, so the study of the small-scale phenomenology and the imposition of the constraint on PBHs helps to identify the correct, viable region of the parameter space, though its impact is less prominent compared to the constraint on $n_s$.

In addition to requiring $f_\text{PBH}\leq1$, we could further constrain the parameter space by considering the mass function $f(M)$ and the associated constraints (see Refs.~\cite{Sasaki:2018dmp, Carr:2020gox, Green:2024bam} for a review). For models whose Power Spectrum peak lies in the frequencies of LISA in the range $10^{-5}$ - $1\,\text{Hz}$, the corresponding Primordial Black Holes are formed with masses of the order $10^{-15}\lesssim M/M_\odot \lesssim 1$ (see e.g. Fig.~6 of Ref.~\cite{Gow:2020bzo} or Fig.~3 of Ref.~\cite{Green:2024bam}), whose lifetime is longer than the age of the Universe. For this range of masses, experimental bounds on $f_\text{PBH}(M)$ mainly affect models with significant PBH production, e.g. $10^{-2}\leq f_\text{PBH}\leq 1$. In the situation under study, the majority of the models with a peak in $\pzeta$ at the scales of LISA and BBO present an extremely small value of $f_\text{PBH}$. Hence, including the constraint on $f(M)$ would not bring a significant change in the available region in parameter space.
The situation is different when we consider shorter reheating phases. In this case, the peak of the Power Spectrum is for many models within the range of ET, around $1$-$10^4\,\text{Hz}$, corresponding to PBHs of masses $10^{-24}\lesssim M/M_\odot \lesssim 10^{-16}$. These PBHs would be evaporating at a high rate or may have already evaporated completely by today, leading to stronger and tighter observational constraints on the abundance $f_\text{PBH}(M)$ (see Fig. 4 of Refs.~\cite{Green:2024bam}).\footnote{The constraints presented in Refs.~\cite{Gow:2020bzo, Green:2024bam} assume that all PBHs have the same mass, i.e., the mass function $f_\text{PBH}(M)$ is a delta function. For some insight into more physical scenarios, see for example \cite{Gorton:2024cdm}.} The inclusion of these constraints represents one more possible avenue to improve our work in the future.

Non-perturbative non-Gaussianities are expected to be present in all inflationary models due to stochastic effects (see, e.g., the recent Review~\cite{Vennin:2024yzl} and references therein). In addition to this, in the current model, we have a large amount of non-Gaussianity localized at the scales that exited the horizon at the transition from SR to USR phases and vise versa (see the discussion in Sec. \ref{sec:cosmological_perturbations}). These Non-Gaussianities may change the shape of the PDF characterising the over-densities at the time of their formation, thereby modifying the predictions of the PBHs abundance as well. Taking into account their effect would require going beyond the cubic-order non-Gaussian corrections to the power spectrum.\footnote{For local-type primordial non-Gaussianities, estimates of the order of magnitude of these corrections have been made in \cite{Taoso:2021uvl, Riccardi:2021rlf}, though they argue that their impact can be reabsorbed by a rescale in the overall amplitude of the power spectrum.} We will leave the study of the impact of the corrections coming from both non-perturbative stochastic effects and model-dependent intrinsic non-Gaussianities to future works.

\section{Gravitational Waves} \label{sec:gw}
\subsection{GW production in USR inflation} \label{sec:gw_usr}

Tensor and scalar perturbations are coupled at second order, to the point that the enhancement of the scalar modes allows them to act as second order source terms for the tensors \cite{Mollerach:2003nq, Ananda:2006af}. The GW produced through this channel is commonly known in the literature as scalar-induced gravitational waves (SIGWs). During SFSR inflation, the amount of SIGWs produced is extremely small, as the scalar modes are of order $\pzeta \sim 10^{-9}$. However, for scenarios like the USR case where scalar perturbations can grow to $\pzeta > 10^{-4}$, their production may also be amplified, leading to a possible detection of their signal with the next generation of interferometers such as LISA \cite{Audley:2017drz, LISACosmologyWorkingGroup:2022jok}, Einstein Telescope \cite{Punturo:2010zz, Maggiore:2019uih}, and even further in the future with BBO \cite{Crowder:2005nr}. 

The production of SIGWs takes place whenever the scalar perturbations re-enter the horizon after inflation. For this work, we assume that every mode of interest re-enters during radiation domination, after reheating. In this setting, the energy density fraction of GW, $\ogw$, can be written as \cite{Espinosa:2018eve},
\begin{align} \label{eq:ogw_k}
    \ogw(k) = c_{g}\,  \Omega_{\mathrm{rad}, 0} \int_{0}^{1} \dd u  \int_{1}^{\infty} \dd s \, \pzeta \lp \frac{k(s - u)}{2} \rp \pzeta \lp \frac{k(s + u)}{2}  \rp {\cal{T}}_{\mathrm{rad}}(u, s) \;,
\end{align}
where it is made explicit that the energy density is scale-dependent. The term $c_{g} \approx 0.4$ represents the number of relativistic degrees of freedom during re-entry (assuming the Standard Model of particle physics), $\Omega_{\mathrm{rad}, 0} = 8 \times 10^{-5}$ is the radiation energy density today, and we include the transfer function ${\cal{T}}_{\mathrm{rad}}$ which carries all the sourcing of tensor modes by the scalars.\footnote{The numerical calculation of Eq.~\ref{eq:ogw_k} throughout this work is performed using the \texttt{SIGWFast} code \cite{Witkowski:2022mtg}.}

\begin{figure}[t!]
    \centering
    \includegraphics[width=0.8\linewidth]{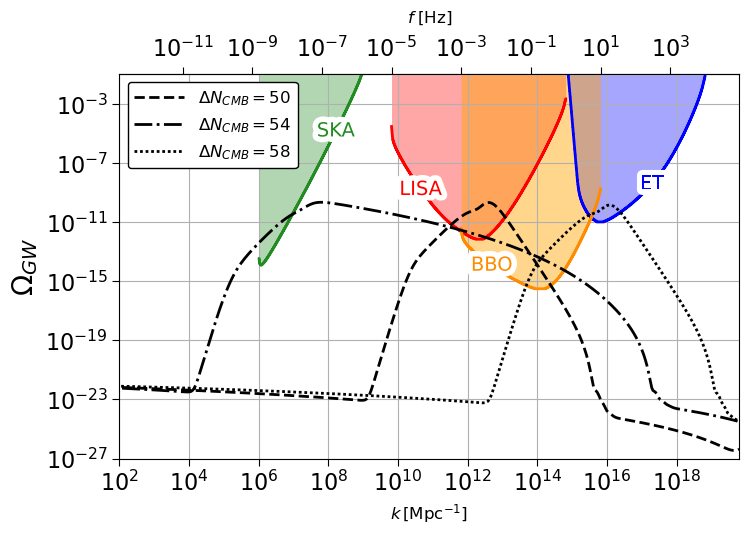}
    \caption{Energy fraction $\ogw$ of three models that passed all large- and small-scale constraints, in terms of frequency (in Hz) and wavenumber (in $\impc$), against the PLISC from LISA, ET, SKA and BBO ($\mathrm{SNR}_{\mathrm{thr.}} = 5$), given the considerations presented in Sec. \ref{sec:gw_constraints}. For different values of $\Delta N_\text{CMB}$, $\ogw$ peaks at different scales, increasing the chances of detecting a GW signal with different experiments.}
    \label{fig:ogw_example}
\end{figure}

In Fig.~\ref{fig:ogw_example}, we show the SIGW energy density spectrum for three representative models that have passed all large- and small-scale constraints. Note that, although LISA and BBO are the main candidates to detect a signal from SIGWs produced by this inflationary model, SKA and ET might be able to do the same for longer and shorter reheating durations, respectively.

The energy density in Eq.~\eqref{eq:ogw_k} assumes that the curvature perturbations are Gaussian. As Fig.~\ref{fig:Pz_fNL_configurations_baseline.pdf} shows, $|f_\text{NL}|\lesssim\mathcal{O}(1)$ during both the SR and the USR phases, so this assumption is reasonable there. At the transitions between the two phases, however, $f_\text{NL}$ develops two large spikes, which may signal sizable non-Gaussian contributions. Estimating this contribution requires a dedicated analysis.
From the definition of the curvature perturbation in \eqref{eq:fNL_local}, once we move to Fourier space and treat $f_\text{NL}$ as a function of three wavenumbers, we can derive the first non-Gaussian contribution to the spectrum of SIGWs, proportional to $f_\text{NL}^2$. These corrections come from substituting two of the curvature perturbations $\mathcal{R}$ in the four-point correlation function with their non-Gaussian part, while taking the Gaussian contribution for the other two. This results in three types of contributions (see Ref.~\cite{Ragavendra:2021qdu} for more details):
\begin{subequations}
\begin{eqnarray}
\ph^{(2-1)}(k) 
&=& 
\frac{32}{225\,\pi^2}\,\frac{1}{k^2\,\eta^2}\nonumber
\,\int \d^3 \bm{q}_1 \int \d^3 \bm{q}_2\, 
Q^{\lambda}(k,q_1)\,Q_{\lambda}(k,q_2)\,\cI(k,q_1)\,\cI(k,q_2)\nonumber\\
& &\times\, k^3\,\frac{\ps(q_2)\,\ps(\vert{\vq_2+\vk}\vert)\,\ps(\vert\vq_1 - \vq_2\vert)}
{q_2^3\,\vert \vq_2 + \vk \vert^3\,\vert{\vq_1 - \vq_2}\vert^3}\nonumber\\
& &\times\, \fnl(q_1,q_2,\vert \vq_1-\vq_2 \vert)\, 
\fnl(\vert \vk - \vq_1 \vert, \vert \vq_2 - \vq_1 \vert, \vert \vk + \vq_2 \vert),
\label{eq:ph-2-1-exp} \\
\ph^{(2-2)}(k) 
&=& 
\frac{32}{225\,\pi^2}\,\frac{1}{k^2\,\eta^2}\,
\int \d^3 \bm{q}_1 \int \d^3 \bm{q}_2\,
Q^{\lambda}(k,q_1)\,Q_{\lambda}(k,q_1)\,\cI^2(k,q_1)\nonumber\\
& & \times\, k^3\,\frac{\ps(\vert\vk-\vq_1\vert)\,\ps(q_2)\,
\ps(\vert\vq_1-\vq_2\vert)}
{q_2^3\,\vert\vk-\vq_1\vert^3\,\vert\vq_1-\vq_2\vert^3}
\fnl^2(q_1,q_2, \vert \vq_1-\vq_2 \vert),
\label{eq:ph-2-2-exp}\\
\ph^{(2-3)}(k) 
&=& 
\frac{32}{225\,\pi^2}\,
\frac{1}{k^2\,\eta^2}\nonumber\,\int \d^3 \bm{q}_1 \int \d^3 \bm{q}_2\, 
Q^{\lambda}(k,q_1)\,Q_{\lambda}(k,q_2)\,
\cI(k,q_1) \cI(k,q_2)\nonumber\\
& & \times\, k^3\,\frac{\ps(q_1)\,\ps(q_2)\,\ps(\vert \vk-\vq_1+\vq_2 \vert)}
{q_1^3\,q_2^3\,\vert \vk-\vq_1+\vq_2 \vert^3}\nonumber\\
& & \times\, \fnl(\vert \vk-\vq_1 \vert, q_2, \vert \vk-\vq_1+\vq_2 \vert)\,
\fnl(\vert \vk+\vq_2 \vert, q_1, \vert \vk_1-\vq_1+\vq_2 \vert).
\label{eq:ph-2-3-exp}
\end{eqnarray}\label{eq:ph-fnl2}
\end{subequations}
These terms are of order $f_\text{NL}^2$ and correspond to specific Feynman diagrams, namely a C-type, a hybrid and a Z-type diagram (see Ref.~\cite{Ragavendra:2021qdu} and references therein); higher-order corrections involve higher powers of $f_\text{NL}$ \cite{Ragavendra:2021qdu, Perna:2024ehx}. In our model, $f_\text{NL}$ reaches large values around the transitions between the SR and USR phases. Since the corrections are given by integrals over all scales, these values can combine with scales where $\pzeta$ is not suppressed and produce a non-negligible contribution. Evaluating it requires computing the six-dimensional integrals in Eq.~\eqref{eq:ph-fnl2}, which calls for Monte Carlo methods and a substantial numerical effort. The non-Gaussian features of our model are similar to those of the models studied in Ref.~\cite{Ragavendra:2021qdu}, which also contain a USR phase induced by a Gaussian feature in the potential. There, the non-Gaussian contributions were found to be comparable to, or even larger than, the Gaussian one around and below the peak of $\Omega_\text{GW}$. Our aim, however, is not a precise computation of the gravitational-wave spectrum. We want to assess how strongly large-scale observational constraints, the duration of reheating and the overproduction of PBHs constrain this class of USR models. We therefore leave the computation of the non-Gaussian contributions to the induced gravitational waves for future work.
\color{black}


\subsection{GW observatories' perspectives} \label{sec:gw_constraints}





Since the first detection of gravitational waves by LIGO~\cite{LIGOScientific:2016aoc}, the possibility of detecting gravitational waves of primordial origin, with ground-based or space-based interferometers, has attracted enormous interest. The next-generation ground-based detectors include the aforementioned Einstein Telescope~\cite{Punturo:2010zz, Maggiore:2019uih}, and also the US-backed Cosmic Explorer~\cite{Reitze:2019iox}. In space, we expect the deployment of LISA~\cite{Seoane:2013qna, Audley:2017drz}, adopted by ESA in 2024 and scheduled for launch in the mid-2030s, which will be complemented by other satellite-based projects such as Taiji~\cite{Hu:2017mde} and TianQin~\cite{TianQin:2015yph}, while more ambitious concepts such as BBO~\cite{Crowder:2005nr} and DECIGO~\cite{Kawamura:2020pcg} have been proposed. At much lower frequencies, pulsar timing array (PTA) collaborations, including NANOGrav, have reported evidence for a stochastic gravitational-wave background~\cite{NANOGrav:2023gor, EPTA:2023xxk, Reardon:2023zen, Xu:2023wog, Zic:2023gta}, whose origin is still under debate.\footnote{Several works have investigated whether this signal could be of primordial origin; see, e.g., Refs.~\cite{Benetti:2021uea, Franciolini:2023pbf}.}. PTA-analysis by future experiments at this range of frequency, as SKA \cite{Weltman:2018zrl}, will help in the search for the source of this signal.


In this work, we focus mainly on interferometers sensitive to small scales, since most of the viable models produce a peak in $\Omega_\text{GW}$ at these scales, as illustrated in Fig.~\ref{fig:ogw_example}. We investigate how much of the parameter space of the model can be probed by LISA and ET, taking into account their respective astrophysical foregrounds. We also comment on the detection prospects for SKA, which is sensitive to lower frequencies, and for BBO, which has a higher sensitivity.
For each model, we compute the predicted signal-to-noise ratio (SNR) for SKA, LISA, BBO and ET. The SNR is defined as
\begin{align}
    \mathrm{SNR}^2 = T \int_0^{\infty} \frac{\ogw(f)^2}{\Omega_{\mathrm{noise}}^2},
\end{align}
where T is the observation time, $\ogw(f)$ is the SIGW signal from the model, $\Omega_{\mathrm{noise}}$ is the effective strain power spectral density written in energy density units. For any given experiment, the observation time $T$ is a function of the total mission duration times its efficiency/duty cycle, $T = T_{\mathrm{obs}} \times \mathrm{(Duty \, cycle)}$. 

For LISA, we have constructed its sensitivity following Refs. \cite{Smith:2019wny, Babak:2021mhe}, while its observation time is expected to be $82\%$ of the total mission duration of 4.5 years, as presented in Table \ref{tab:detector_characteristics}. For every other experiment, we have set a duty cycle of $100\%$. SKA's observation time follows a reference timeline for PTA observatories, $T_{\mathrm{obs}} = 15 \, \mathrm{yr}$, which is consistent with the fact that the lowest frequencies detected for a PTA experiment are on the order of $1/T_{\mathrm{obs}}$. The SKA strain we use is given by Refs. \cite{Schmitz:2020syl, Schmitz:2020aaa}. For ET, we set $T_{obs} = 1 \, \mathrm{yr}$, following \cite{Caprini:2024ofd}. We make use of the latest official 10 km sensitivity curve ET2026a.~\footnote{The sensitivity curve is available at \url{https://gitlab.et-gw.eu/pub/et-sensitivity-curves}. The ET collaboration has made use of the \texttt{pygwinc} package \cite{2020ascl.soft07020R}.} Finally, for BBO, we have also set $T_{obs} = 1 \, \mathrm{yr}$, while the sensitivity was taken from Refs. \cite{Schmitz:2020syl, Schmitz:2020aaa}.

We also present the power law integrated sensitivity curves ~\footnote{We followed the PLISC computation procedure as detailed in \cite{Babak:2021mhe}, following an experiment's official guidelines and noise response.} for the analysed experiments, considering the threshold signal-to-noise ratio to be $\mathrm{SNR}_{\mathrm{thr.}} = 5$, which is a common choice in the literature \cite{Caprini:2024ofd}. As a general rule-of-thumb, if the $\ogw$ curve from a model intersects the PLISC from an experiment, it is indicative that such a signal may be detected by the experiment in question ($\mathrm{SNR}$ > $\mathrm{SNR}_{\mathrm{thr.}}$). Otherwise, the signal is too weak.



The SNR being larger than the chosen threshold for the PLISC does not indicate that such a model can be probed by an experiment. The detection depends on the expected astrophysical foregrounds (AFG). Each experiment has a different main source of foreground, and in this work, we consider the ones presented in Ref. \cite{Caprini:2024ofd}. Therefore, the detection/identification of the SIGW background for each model depends on its SNR being larger than the SNR of the AFG, $\mathrm{SNR}_{\mathrm{model}} > \mathrm{SNR}_{\mathrm{AFG}}$.

For LISA, the main AFG comes from extragalactic white dwarf binaries, leading to $\mathrm{SNR}_{\mathrm{AFG, LISA}} = 113.3$. For ET, the foreground comes mainly from a background of general compact binary mergers, $\mathrm{SNR}_{\mathrm{AFG, ET}} = 26.5$~\footnote{There is a slight update for the AFG for ET in comparison to our previous work Ref. \cite{Iacconi:2024hmg} due to a coding correction.}. For SKA, supermassive black hole binaries are expected to dominate \cite{Caprini:2024ofd}. However, we chose not to include this foreground, using the white noise-only sensitivity for the PLISC and SNR results, so that we could highlight the scenario's potential of producing large GW at SKA scales. The same is done for BBO. Therefore, in their case, the detection threshold is chosen to be the same as the one used for the PLISC, $\mathrm{SNR}_{\mathrm{detec.}} = 5$.

\begin{table}[htbp]
\centering
\setlength{\tabcolsep}{8pt}
\renewcommand{\arraystretch}{1.3}
\begin{tabular}{|l|c|c|c|}
\hline
\multicolumn{1}{|c|}{\multirow{2}{*}{\textbf{Detector}}} & \multicolumn{3}{c|}{ Characteristics} \\
\cline{2-4}
 & \textbf{$T_{\mathrm{obs}}$} & Duty cycle & $\mathrm{SNR}_{\mathrm{detec./AFG}}$\\
\hline\hline
SKA      & 15 & $100\%$ & 5\\
\hline
LISA     & 4.5 & $82\%$ & 113.3\\
\hline
ET       & 1 & $100\%$  & 26.5\\
\hline
BBO      & 1 & $100\%$  & 5 \\
\hline
\end{tabular}
\caption{Observing time and efficiency for the four experiments in our analysis. For SKA, we choose a maximum efficiency of $100\%$ over an observation time of $T_{\mathrm{obs}} = 15 \, \mathrm{yr.}$, given that the lowest frequencies detected for a PTA experiment are of order $1/T_{\mathrm{obs}}$. For LISA, we consider an $82\%$ duty cycle over a mission duration of 4.5 years, while for ET and BBO we consider a $1 \, \mathrm{yr.}$ observation time at $100\%$ duty cycle.}
\label{tab:detector_characteristics}
\end{table}

\begin{figure}[h!]
    \centering
    \includegraphics[width=0.8\linewidth]{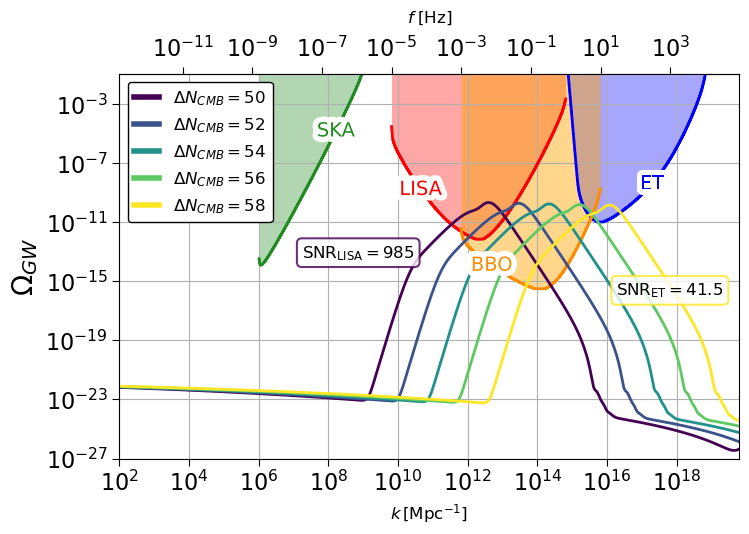}
    \caption{We plot the energy fraction $\ogw$ in terms of frequency (in Hz) and wavenumber (in $\impc$) for a single choice of parameters ($\alpha = 1/3$, $A = 1.73 \times 10^{-3}$, $\phi_0 = 3.22$, $\sigma = 1.73 \times 10^{-2}$, $\delta = 3.23 \times 10^{-5}$), using different values of $\Delta N_\text{CMB} \in \{50, 52, 54, 56, 58\}$. We include the PLISC from LISA, ET, SKA and BBO ($\mathrm{SNR}_{\mathrm{thr.}} = 5$). The $\ogw$ peaks at different scales, depending on the $\dncmb$ value: higher frequencies for higher values of $\dncmb$. The lowest value of $\dncmb$ leads to a detection by LISA ($\mathrm{SNR} = 985$), while the highest value leads to detection by the ET ($\mathrm{SNR} = 41.5$).}
    \label{fig:ogw_example_2}
\end{figure}

Our results in terms of the number of e-folds before the end of inflation, $\dncmb$, are summarised in Table \ref{tab:detector}. Each experiment has a favoured number of e-folds of inflation that it can probe best. For LISA, $\dncmb = 52$ is favoured, in which $12$ out of $103$ models present SNR large enough to be detected. The same behaviour follows for BBO and ET: for larger frequencies, a larger value of $\dncmb$ leads to a larger number of possible detections. All models at $\dncmb = \{52, 54\}$, and all but one for $\dncmb = 52$, are detectable by BBO; intermediate frequencies and intermediate $\dncmb$ values are related. Meanwhile, the only model that reaches the ET AFG-sensitivity threshold has $\dncmb = 58$, as expected due to the higher frequencies probed by ET. This behaviour was already expected; for the same model parameters, a higher value of $\dncmb$ leads to a higher frequency for the peak position of the enhanced power spectrum. We show this behaviour for a single choice of the model parameters in Fig. \ref{fig:ogw_example_2}.

\begin{figure}[h!]
    \centering
    \begin{subfigure}[t]{0.49\linewidth}
        \centering
        \includegraphics[width=\linewidth]{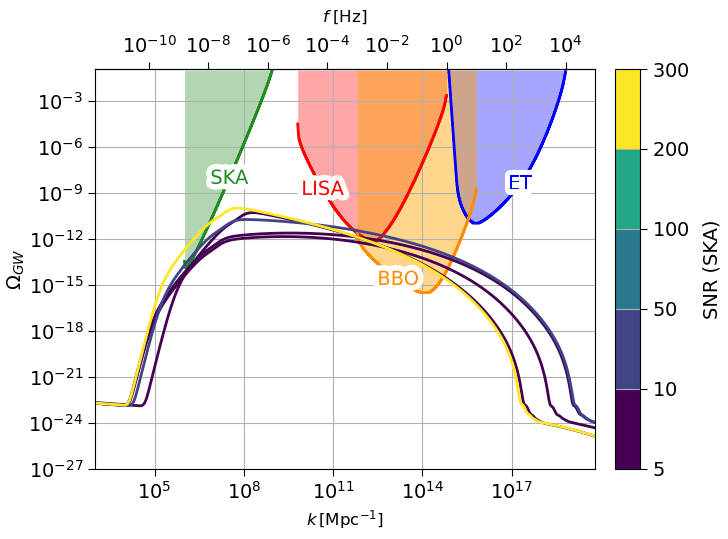}
        \caption{SKA.}
        \label{fig:sigw_ska}
    \end{subfigure}
    \hfill
    \begin{subfigure}[t]{0.49\linewidth}
        \centering
        \includegraphics[width=\linewidth]{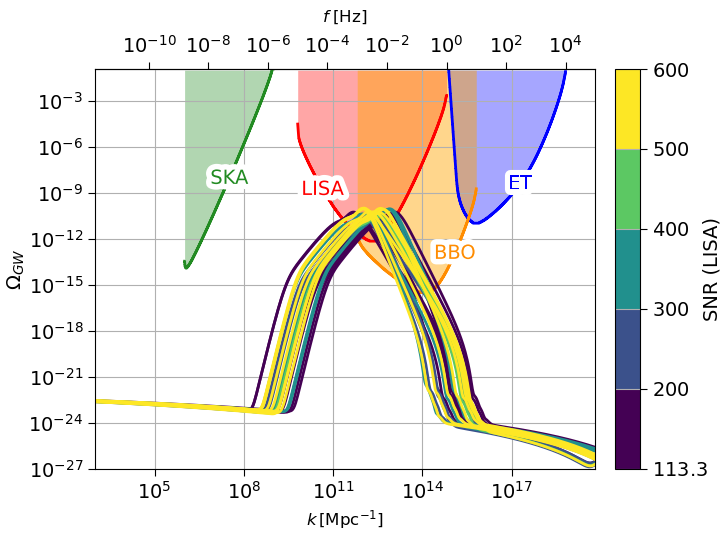}
        \caption{LISA.}
        \label{fig:sigw_lisa}
    \end{subfigure}

    \vspace{0.5em}

    \begin{subfigure}[t]{0.49\linewidth}
        \centering
        \includegraphics[width=\linewidth]{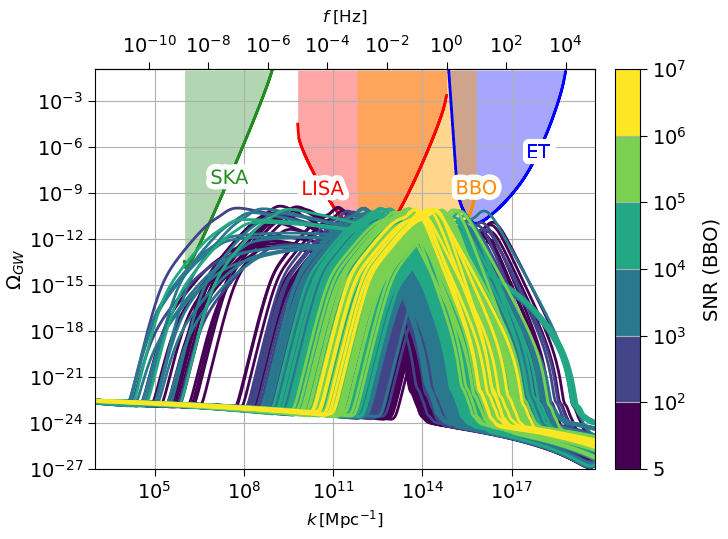}
        \caption{BBO.}
        \label{fig:sigw_bbo}
    \end{subfigure}
    \hfill
    \begin{subfigure}[t]{0.49\linewidth}
        \centering
        \includegraphics[width=\linewidth]{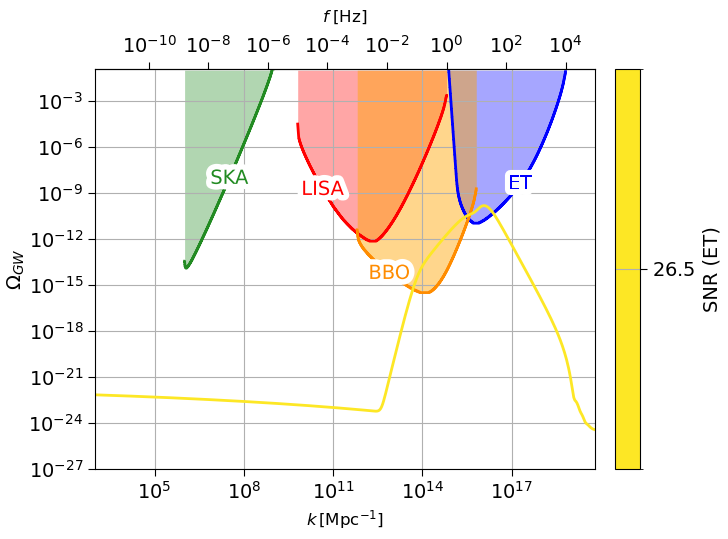}
        \caption{Einstein Telescope.}
        \label{fig:sigw_et}
    \end{subfigure}
    \caption{Energy fraction $\ogw$ in terms of frequency (in Hz) and wavenumber (in $\impc$), against the PLISC from LISA, ET, SKA and BBO ($\mathrm{SNR}_{\mathrm{thr.}} = 5$), given the considerations presented in \ref{sec:gw_constraints}. For each experiment, we only show the models that can be detected following $\mathrm{SNR}_{\mathrm{model}} > \mathrm{SNR}_{\mathrm{AFG}}$. The SKA-detectable models present a broad spectrum, while for LISA and ET they present a narrower profile.}
    \label{fig:sigw_all}
\end{figure}

The $\ogw$ and their respective SNR for the models that can be detected by the GW experiments are plotted in Fig. \ref{fig:sigw_all}. In \ref{fig:sigw_ska} we see that the frequency profiles of the SKA-detectable models are different from those detectable by LISA and ET: given the large scale and PBH constraints, the only available models for SKA detection have really large spectral width. Moreover, although SKA and BBO will operate in frequencies almost $20$ orders of magnitude apart, the SKA-detectable models produce a signal so wide that they can also be detectable by BBO as well, Fig. \ref{fig:sigw_bbo}.

\begin{table}[h!]
\centering
\setlength{\tabcolsep}{8pt}
\renewcommand{\arraystretch}{1.3}
\begin{tabular}{|l|c|c|c|c|c|}
\hline
\multicolumn{1}{|c|}{\multirow{2}{*}{\textbf{Detector}}} & \multicolumn{5}{c|}{\boldmath$\Delta N_{\mathrm{CMB}}$} \\
\cline{2-6}
 & \textbf{50} & \textbf{52} & \textbf{54} & \textbf{56} & \textbf{58} \\
\hline\hline
SKA      & 0 & 0 & 2 & 1 & 2 \\
\hline
LISA     & 9 & 12 & 6 & 0 & 0 \\
\hline
ET       & 0 & 0 & 0 & 0 & 1 \\
\hline
BBO      & 95 & 103 & 133 & 138 & 117 \\
\hline\hline
Total \# of models & 101 & 103 & 133 & 139 & 132 \\
\hline
\end{tabular}
\caption{For each experiment and each choice of $\dncmb$, we show the number of models whose SNR exceeds the detection threshold, out of the models that respect all CMB and $\fpbh$ constraints.}
\label{tab:detector}
\end{table}

\section{Conclusion}
\label{sec:conclusion}

In this paper, we have considered a modified version of the Singular $\alpha$-attractor model that presents an intermediate phase of USR. We limited the parameter space under study by using phenomenological relations among the parameters of the model, and we studied its background evolution and its 2- and 3-point functions. We explored the small-scale phenomenology and found the parameter space that leads to a sufficient production of SIGWs, enough to be detected by future experiments. In order to make meaningful predictions, we first imposed the large-scale constraints, including the effect of reheating, and used the theoretical bound of no overproduction of PBHs to further constrain the parameter space.

The main results that we want to highlight are the following:
\begin{itemize}
    \item The duration of reheating doesn't strongly affect the number of models that are ruled out, i.e. it doesn't drastically change the size of the region in the parameter space consistent with large-scale constraints, contrary to what was found in other inflationary scenarios \cite{Iacconi:2024hmg}. Nonetheless, it changes where this region is located in the parameter space, leading to models that enhance the spectrum of SIGWs at different scales (see more details in the following);
    \item The spectral index $n_s$ is the main constraining observable, while its running $\alpha_s$, the tensor-to-scalar ratio $r$, the equilateral and squeezed reduced bispectrum $f_\text{NL}$ and $\mu$-distortions exclude only a few (if any) models. This shows, on one hand, how at the CMB scale the dynamics of the model is purely single-field slow-roll, independently of the choice of parameters; on the other, it demonstrates once again the importance that new data on large-scale observables like $n_s$ can have to determine the viability of an inflationary model;
    \item The upper bound on $f_\text{PBH}$ is able to further rule out around twenty models in the parameter space, for all values of $\Delta N_\text{CMB}$. This has a much smaller impact on the overall viable region in parameter space, once again in contrast with previous results \cite{Iacconi:2024hmg}. Rather than considering it a characteristic of all models presenting a phase of USR, we believe it depends on the lack of selected models with extremely high power spectra. 
    \item The reduced bispectrum $f_\text{NL}$ remains almost constant at all scales, except at those corresponding to the onset and end of the USR phase. There, $f_\text{NL}$ deviates from its local form and shows spike-like behavior, together with fast oscillations. The fast growth of non-Gaussianities at these scales signals the sudden transition between different dynamical regimes and is related to the nulling of inflationary correlators \cite{Balaji:2022zur}. While there is no expectation of being able to measure and distinguish these primordial non-Gaussianities from those of astrophysical origin in the near future, such large divergences from a Gaussian distribution may have a huge impact on both the production of PBHs and SIGWs (see the discussion in Sec.\ref{sec:pbh} and Sec.\ref{sec:gw_usr}, respectively).
    \item The possibility of detection with different future GW experiments depends greatly on the duration of reheating. Shorter reheating phases move the peak of the power spectrum towards larger scales, but the constraints at the CMB limit the models that survive with a sufficiently amplified spectrum, ending up with just one parameter choice whose SIGWs might be detected by ET. At smaller scales, i.e., longer duration of reheating, the GW signal may be able to overcome the astrophysical foregrounds and be detected by LISA. The SKA experiment is a peculiar case since it could observe a stochastic background of primordial GWs even if $\Delta N_\text{CMB}$ is large, thanks to the fact that some models present a power spectrum amplified over a large range of scales. Finally, thanks to its groundbreaking sensitivity, BBO would, in principle, be able to test the presence of a SIGW signal from almost all models for all durations of reheating. Keep in mind, however, that these results have been obtained with the noise-only sensitivity curve; therefore, the actual number of "detectable" models may be much smaller.
\end{itemize}

Our analysis is performed within the three-parameter family of models defined by the relations between $\alpha$ and $\phi_0$ and between $A$ and $\sigma$, Eq.~\eqref{eq:parameter_relations}. These relations exploit the partial degeneracies among the five parameters of the potential~\eqref{eq:potential_singular_alpha_bump_1} and select, for each geometry of the potential, the configuration of the bump with the strongest enhancement of the power spectrum, the regime relevant for PBHs and SIGWs. Within this family, the height of the peak already spans the whole range of phenomenological interest, from models with a negligible enhancement to models excluded by PBH overproduction. Moreover, the large-scale observables are controlled mainly by $\delta$ and are essentially insensitive to the bump. We therefore expect our main conclusions to hold beyond the specific relations adopted here. A full exploration of the five-dimensional parameter space would mainly affect the shape and position of the peak, and hence the details of the PBH mass function and of the SIGW spectrum, possibly enlarging the region of viable models. We leave this analysis for future work.

Besides extending the analysis to the full parameter space, our work can be developed in several directions. First, a more realistic treatment of reheating, beyond a constant equation of state and perturbative decay, could be implemented, for example with the parametrisation of Ref.~\cite{Martin:2014nya}. Second, while the large-scale constraints are unaffected, since the dynamics at CMB scales is slow-roll and $f_\text{NL}$ is small there, the effects of non-Gaussianity should be included in the small-scale predictions. Finally, the large non-Gaussianity produced at the transitions between the slow-roll and USR phases calls for a careful assessment of perturbativity, including the loop corrections induced by the USR phase, whose impact on large scales is still debated~\cite{Kristiano:2022maq}. Upcoming CMB observations, which will sharpen the determination of $n_s$, and future interferometers such as LISA will test the predictions of this class of models on both large and small scales.

\section*{Acknowledgments}
The authors are particularly grateful to Laura Iacconi and H. V. Ragavendra for useful correspondence.
This study was financed in part by the Coordenação de Aperfeiçoamento de Pessoal de Nível Superior - Brasil (CAPES) - Finance Code 001.
MB was supported by the Coordenação de Aperfeiçoamento de Pessoal de Nível Superior - Brasil (CAPES).
LFG thanks Fundação Araucária for financial support.
FTF acknowledges financial support from the National Scientific and Technological Research Council (CNPq, Brazil).
We acknowledge the use of \texttt{PyTransport}~\cite{Mulryne:2016mzv, Ronayne:2017qzn}, \texttt{pbhstat}~\cite{Cole:2025tel} and \texttt{SIGWfast}~\cite{Witkowski:2022mtg}. This work made use of the CHE cluster, managed and funded by COSMO/CBPF/MCTI, with financial support from CNPq, FINEP and FAPERJ.

\newpage 
\appendix

\section{Full description of the model}
\label{sec:appendix_description}

The simplest singular T-model from \cite{Kallosh:2025sji} is given by 
\begin{align}
    V(\phi) = \tanh^{2}\left(\frac{\phi}{\sqrt{6 \alpha}}\right) + \delta \sinh^2\left(\frac{\phi}{\sqrt{6 \alpha}}\right) \label{eq:potential_singular_alpha}
\end{align}
Inflationary models that add a USR phase by means of adding a Gaussian bump are analysed in \cite{Mishra:2019pzq}. In this paper, we investigate the consequences of adding such a bump into the singular T-models from \cite{Kallosh:2025sji}, in particular in the simplest case given by \eqref{eq:potential_singular_alpha}. The total scalar field potential is then
\begin{align}
    V(\phi) = \tanh^{2}\left(\frac{\phi}{\sqrt{6 \alpha}}\right) \left(1 + A \exp\left[\frac{-(\phi - \phi_0)^2}{(2 \sigma^2)}\right]\right) + \delta \sinh^2\left(\frac{\phi}{\sqrt{6 \alpha}}\right) \label{eq:potential_singular_alpha_bump}
\end{align}
where $A$ gives the height of the bump, $\pp$ gives the location of the bump in the scalar potential, and $\s$ is the variance/width of the Gaussian curve.

In order to understand how the background and scalar perturbations behave as a function of the free parameters of the model, we define a \textbf{baseline model} with the following choice of parameters:
\begin{align}
    \al = 1/3, \quad \del = 2 \times 10^{-5}, \quad A = 0.0033, \quad \s = 0.025, \quad \pp = 3.0\,,
\end{align}
and we make small variations of each parameter, separately. For the perturbative analysis, we choose the number of e-folds between the CMB and the end of inflation to be $\Delta N_{\textrm{CMB}} = 55$.

Let us comment here that all the variations applied to the five parameters of the model are extremely small, orders of magnitude smaller than their first significant digit. This contributes to demonstrating how fine-tuned inflationary models are that present a phase of USR, where just a small deviation of one parameter can increase by orders of magnitude the total amplification of the power spectrum, or may cause the field to be stuck before the Gaussian bump, preventing the model from gracefully reaching the end of inflation.

\subsection{Variation of \texorpdfstring{$\al$}{a}}
\label{sec:appendix_sec_alpha}

\begin{figure}[H]
    \centering
    \includegraphics[width=0.45\linewidth]{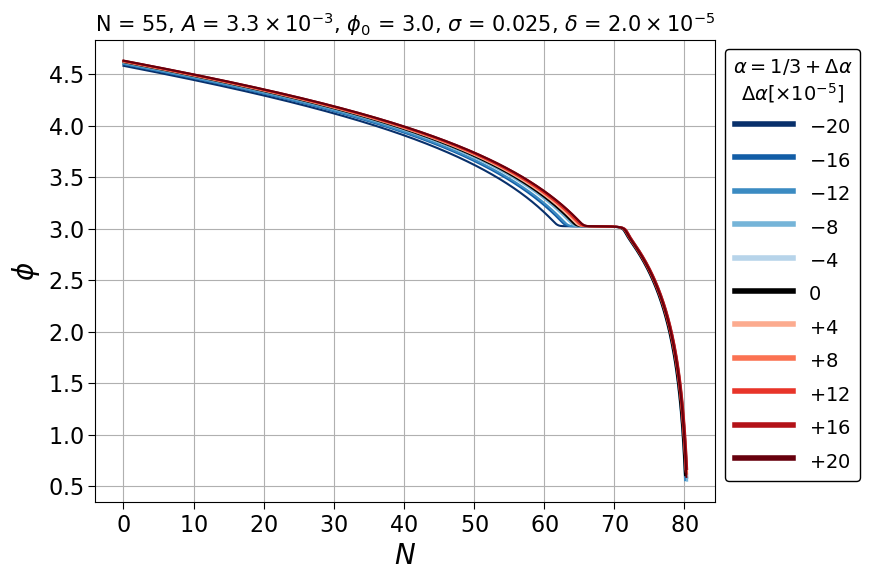}
    \includegraphics[width=0.45\linewidth]{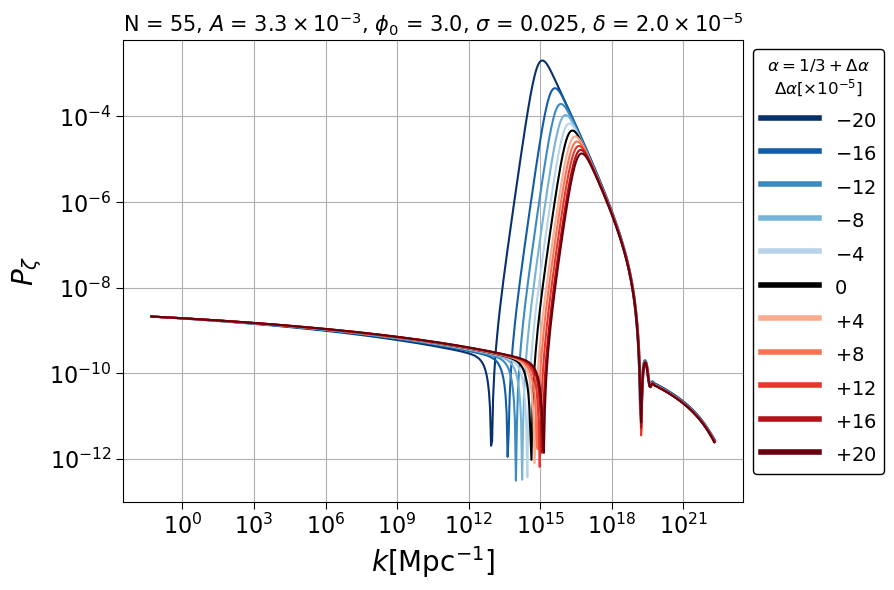}
    \caption{Evolution of the scalar field $\phi(N)$ (\textit{Left}) and scalar power spectrum $\pzeta(k)$ (\textit{Right}) for small variation of $\al$ w.r.t. the baseline model (the black line with $\Delta \al = 0$ in the plots). Smaller values of $\al$ are in shades of blue, while larger values are in shades of red.}
    \label{fig:background_Pz_alpha}
\end{figure}

We begin by varying $\al$ around its baseline value, while the other parameters are unchanged. In particular, we compute the background and the scalar Power Spectrum for $\al \pm \Delta\al$, with $\Delta\al=[-20; 20]\times10^{-5}$, and we show in Fig.\ref{fig:background_Pz_alpha} the evolution of $\phi$ in terms of the number of e-folds $N$ (on the left), and $\pzeta$ as a function of the wavenumber $k$.

As expected, when we lower the value of $ \ alpha$ while keeping the Gaussian bump fixed at the same position, the plateau extends to lower values of the field, and therefore the velocity of the inflaton is smaller when it reaches the bump. This means that it takes more time for the field to pass through it, and the USR phase lasts longer, with more scales that exit the horizon during this period and get enhanced. In other words, we conclude that a \textbf{larger $\al$} leads to a \textbf{shorter} USR stage, which consequently leads to a \textbf{smaller amplification} of the scalar power spectrum.

\subsection{Variation of \texorpdfstring{$\del$}{d} and \texorpdfstring{$\pp$}{phi}}

Similar consideration to the $ \ alpha$ case can be made when we consider variations of $\delta$ or variations of $\phi_0$. In the former case, smaller values of $\delta$ push the singularity farther away from the bump. The plateau will have a smaller slope, and the velocity of the field when approaching the bump will be smaller, leading to a longer USR phase and a larger amplification of the $\pzeta$. In the latter case, is the contrary. In order to reduce the velocity of the inflaton field at the onset of the USR period, it is necessary to increase the value of $\phi_0$ while leaving the other parameters unaltered. In this way, the Gaussian bump will be located nearer the plateau, and the Power Spectrum will receive a large enhancement due to the longer time spent outside the attractor solution.

\begin{figure}[H]
    \centering
    \includegraphics[width=0.45\linewidth]{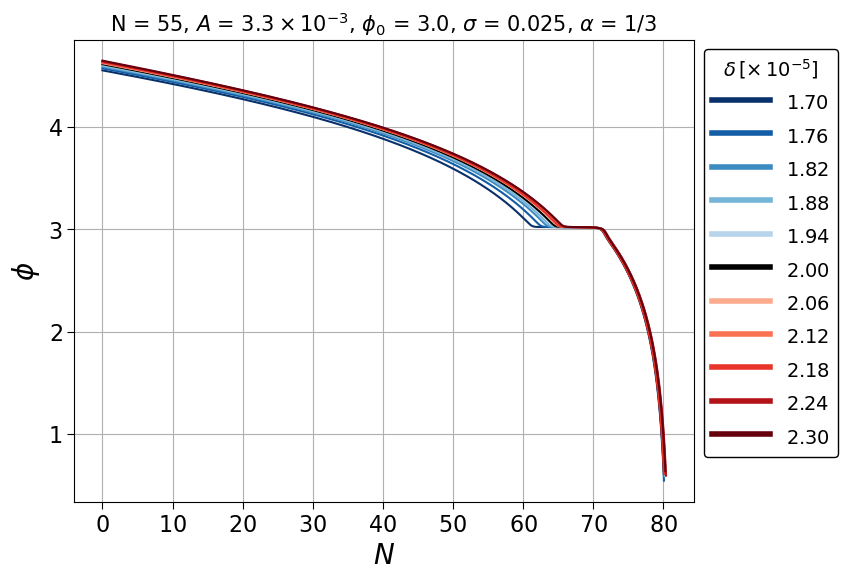}
    \includegraphics[width=0.45\linewidth]{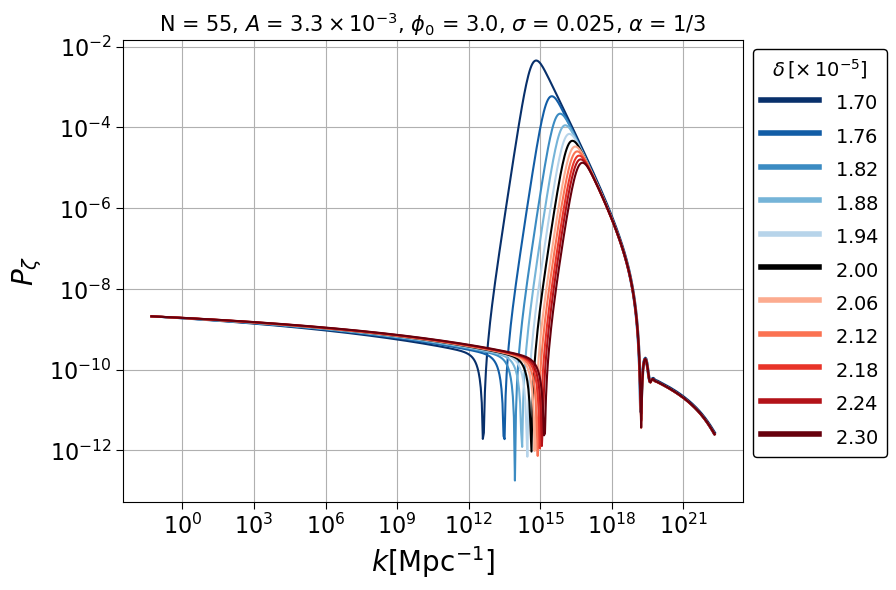}
    \caption{Evolution of the scalar field $\phi(N)$ (\textit{Left}) and scalar power spectrum $\pzeta(k)$ (\textit{Right}) for small variation of $\delta$ w.r.t. the baseline model (the black line with $\Delta \delta = 0$ in the plots). Smaller values of $\delta$ are in shades of blue, while larger values are in shades of red.}
    \label{fig:background_Pz_delta}
\end{figure}

\begin{figure}[H]
    \centering
    \includegraphics[width=0.45\linewidth]{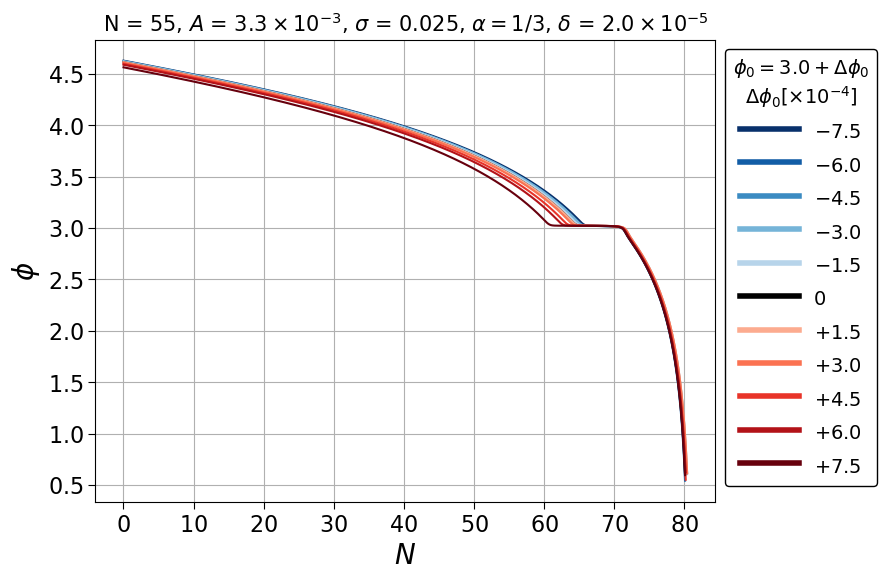}
    \includegraphics[width=0.45\linewidth]{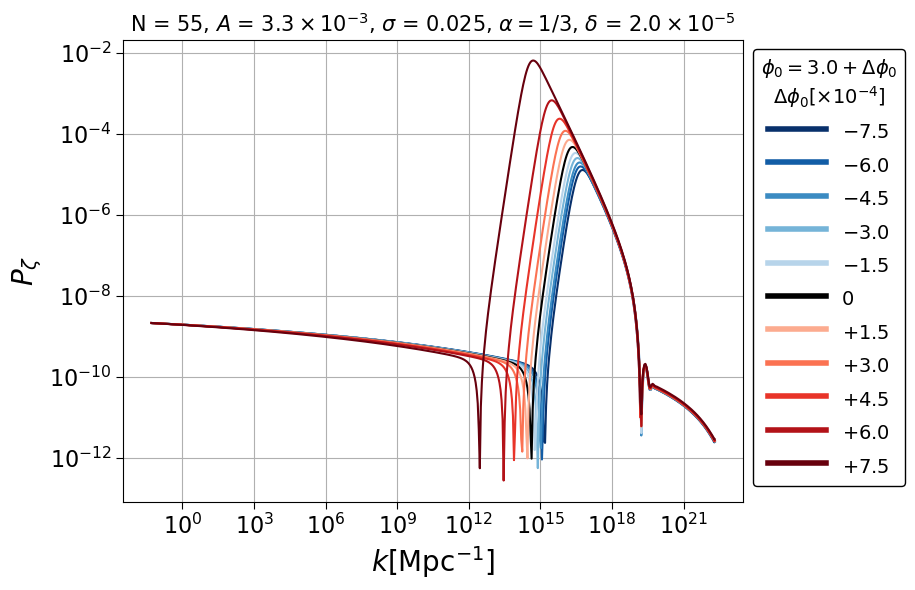}
    \caption{Evolution of the scalar field $\phi(N)$ (\textit{Left}) and scalar power spectrum $\pzeta(k)$ (\textit{Right}) for small variation of $\phi_0$ w.r.t. the baseline model (the black line with $\Delta \phi_0 = 0$ in the plots). Smaller values of $\phi_0$ are in shades of blue, while larger values are in shades of red.}
    \label{fig:background_Pz_phi0}
\end{figure}

These results are shown in Fig.\ref{fig:background_Pz_delta} and Fig.\ref{fig:background_Pz_phi0}, where we present the evolution of the field as a function of the number of e-folds on the left part of the figures and the scalar $\pzeta$ on the right, for different choices of $\delta$ and $\phi_0$, respectively. As in the $\al$ case, the baseline model is depicted in black, while the other models are identified by their amount of displacement from the baseline, $\Delta \delta$ and $\Delta \phi_0$.

\subsection{Variation of \texorpdfstring{$A$}{A} and \texorpdfstring{$\s$}{s}}

Finally, we study the changes in the dynamics of the system when we vary $A$ and $\sigma$, separately, and with the other parameters fixed at their baseline values. 

\begin{figure}[H]
    \centering
    \includegraphics[width=0.45\linewidth]{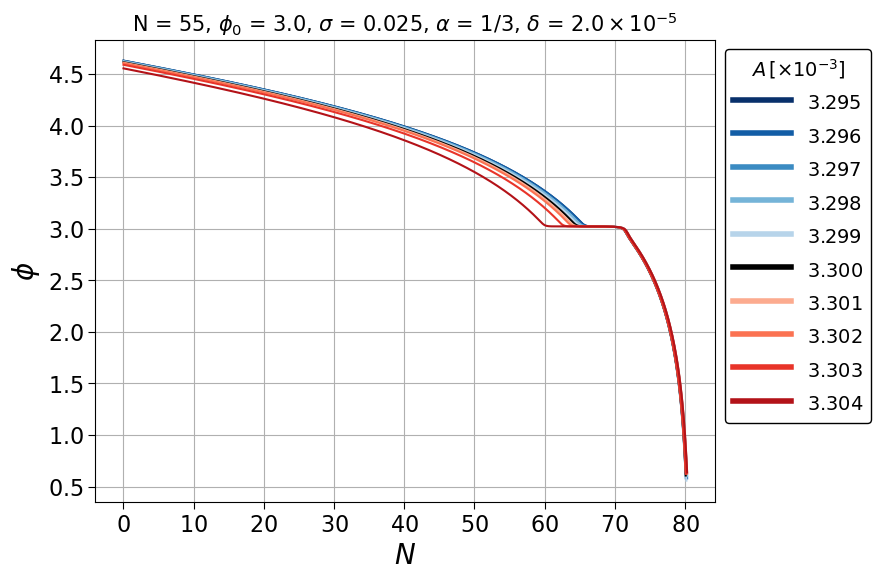}
    \includegraphics[width=0.45\linewidth]{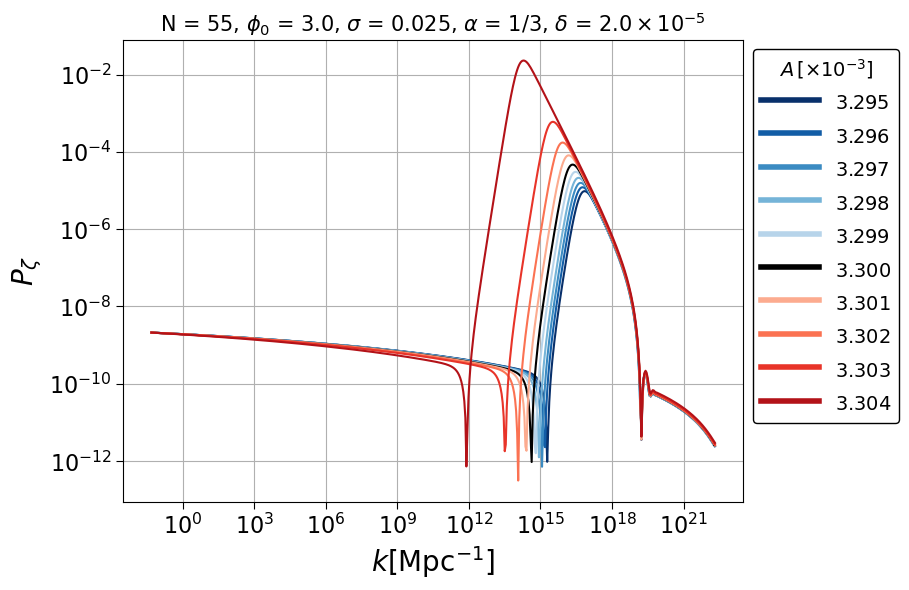}
    \caption{Evolution of the scalar field $\phi(N)$ (\textit{Left}) and scalar power spectrum $\pzeta(k)$ (\textit{Right}) for small variation of $A$ w.r.t. the baseline model (the black line with $\Delta A = 0$ in the plots). Smaller values of $A$ are in shades of blue, while larger values are in shades of red.}
    \label{fig:background_Pz_A}
\end{figure}

\begin{figure}[H]
    \centering
    \includegraphics[width=0.45\linewidth]{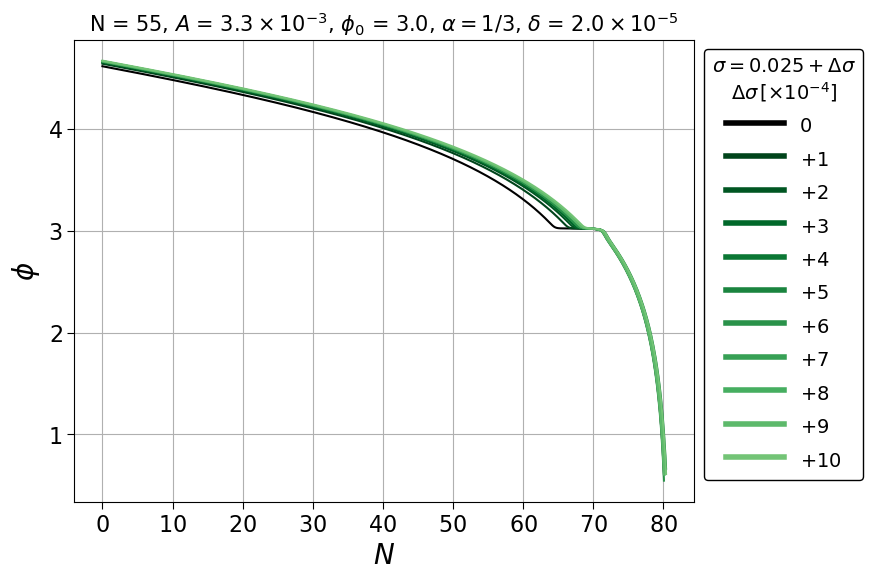}
    \includegraphics[width=0.45\linewidth]{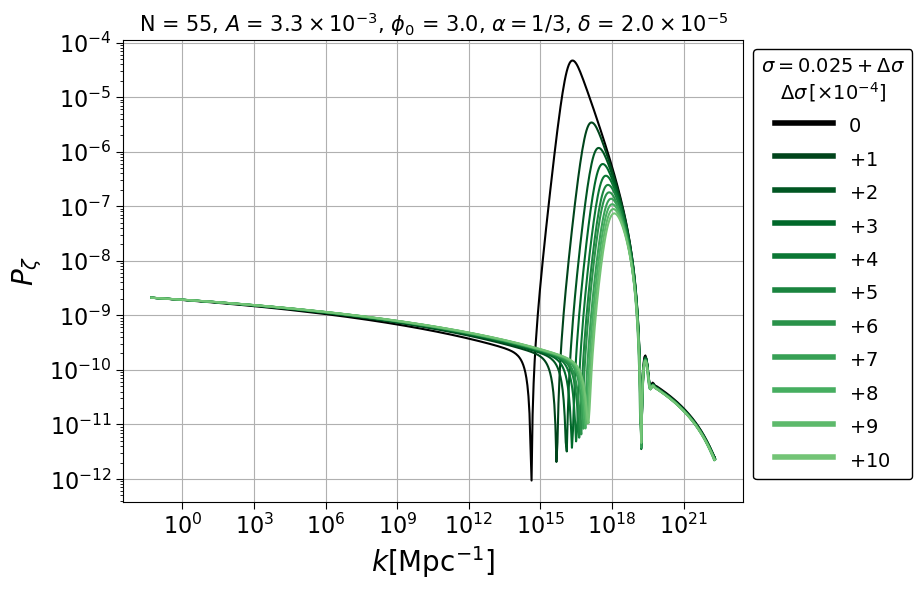}
    \caption{Evolution of the scalar field $\phi(N)$ (\textit{Left}) and scalar power spectrum $\pzeta(k)$ (\textit{Right}) for small variation of $\sigma$ w.r.t. the baseline model (the black line with $\Delta \sigma = 0$ in the plots). The increments to $\sigma$ are represented in shades of green.}
    \label{fig:background_Pz_sigma}
\end{figure}

Since $A$ controls the height of the bump and $\sigma$ defines its width, their effects are opposite. By increasing $A$, we make it harder for the field to pass through the bump, as it needs a higher kinetic energy. This means that, even if the field is able to overcome the bump, it will require more time, and the Power Spectrum will have a higher peak (see Fig.\ref{fig:background_Pz_A}). On the contrary, by increasing $\sigma$ while keeping $A$ fixed, we spread the bump over a larger range of field values. The inflaton manages to "fly over" the bump faster even with a smaller velocity, and the USR period will end faster with a reduced enhancement of $\pzeta$. The field evolution and the Power Spectrum for variations of $\sigma$ are presented in Fig.\ref{fig:background_Pz_sigma}, where this time we only add a small quantity to its baseline value.

\section{Finding relations among the parameters}
\label{sec:appendix_relations}

The potential in \eqref{eq:potential_singular_alpha_bump_1} has 5 parameters that concur together to the evolution of the background and to the final shape of the power spectrum (remember that the overall scale of inflation $V_0$ is fixed by asking the power spectrum amplitude at the CMB scale to be equal to its observed Planck value~\cite{Planck:2018vyg}). In particular, they define the duration of the USR phase and the scales affected by it, hence the phenomenology that can be expected at small scales. 

\begin{figure}[htbp]
    \centering
    \begin{subfigure}[t]{0.49\linewidth}
        \centering
        \includegraphics[width=\linewidth]{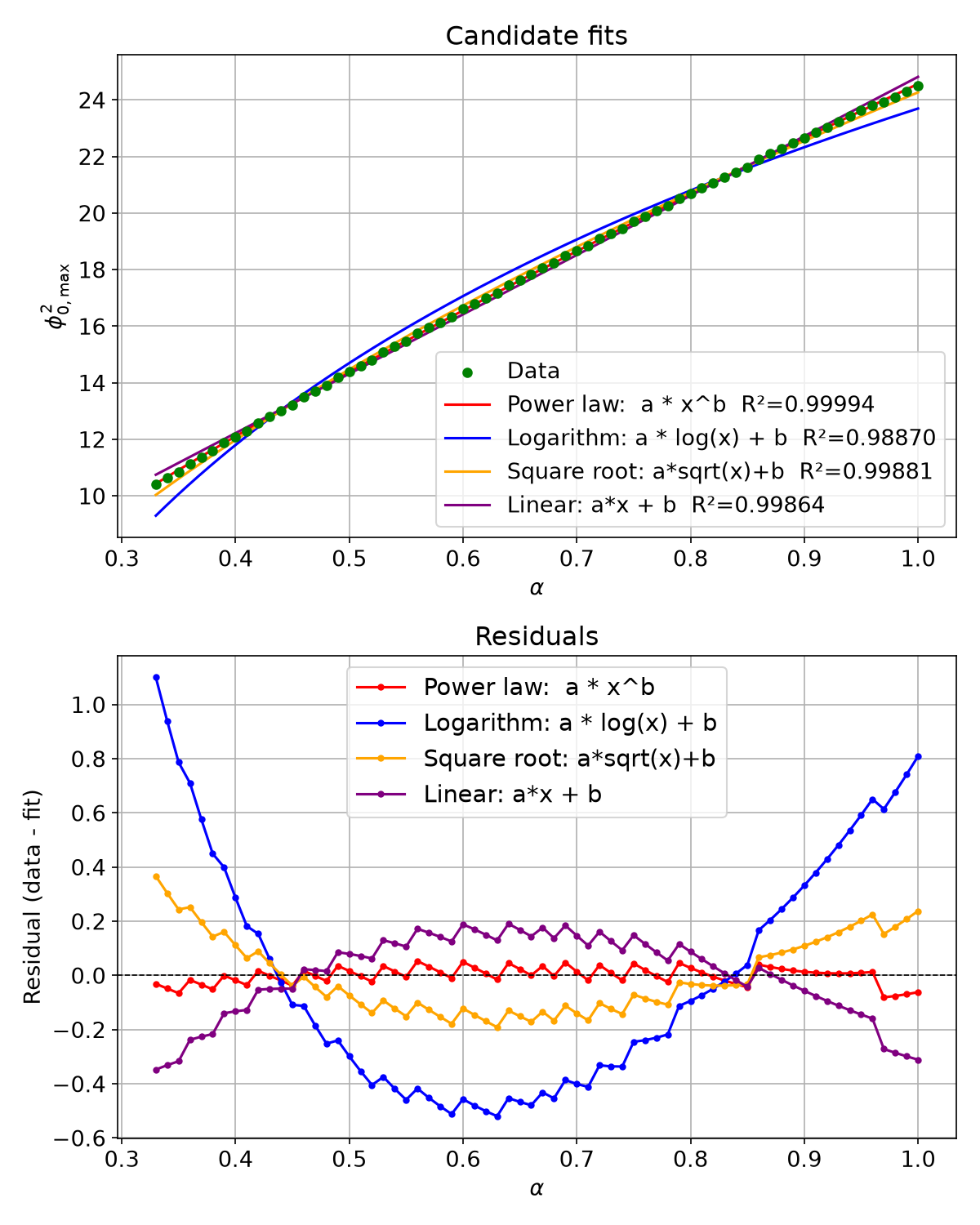}
        \caption{Parameters $\phi_0$ and $\alpha$.}
        \label{fig:fit_phi0_alpha}
    \end{subfigure}
    \hfill
    \begin{subfigure}[t]{0.49\linewidth}
        \centering
        \includegraphics[width=\linewidth]{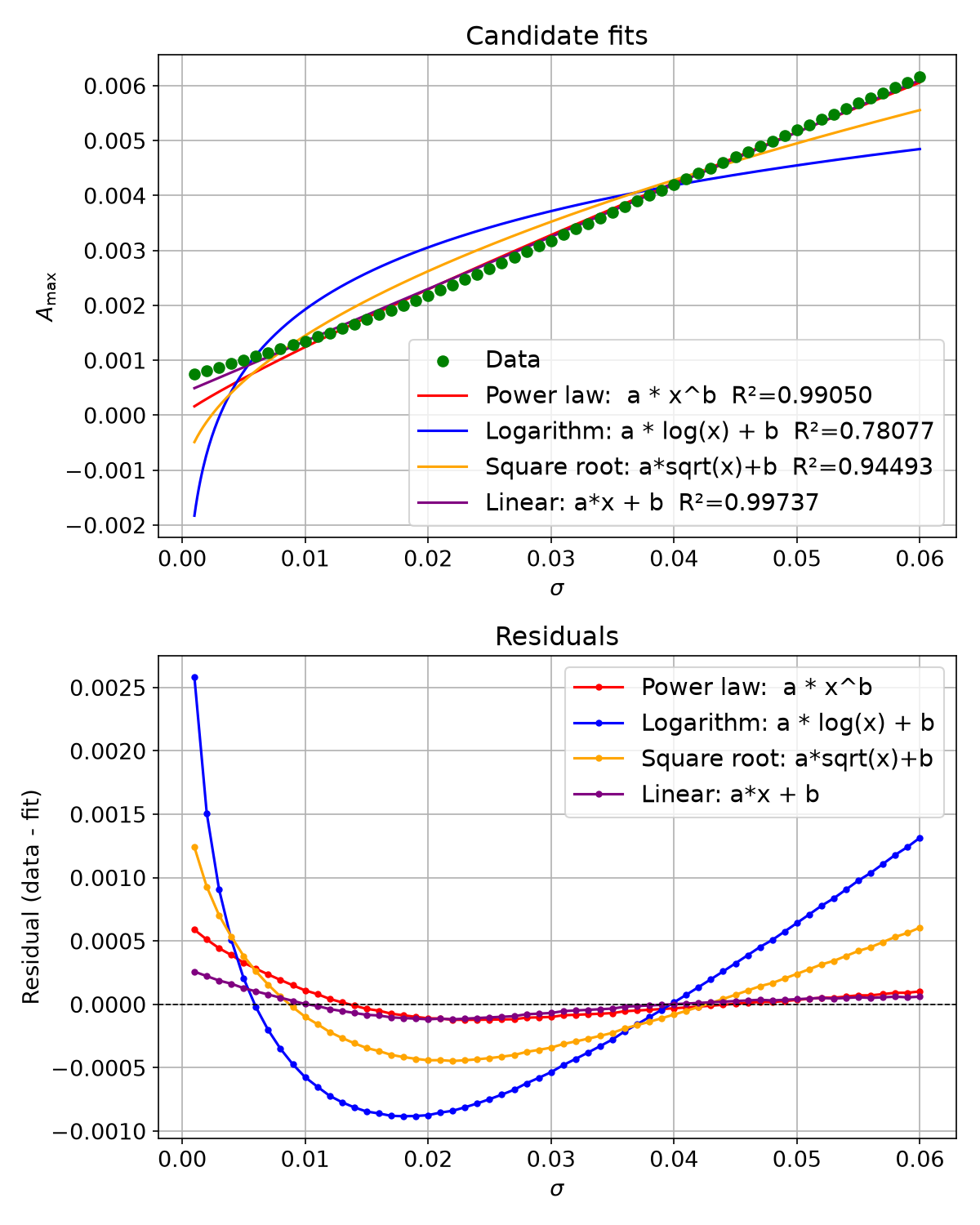}
        \caption{Parameters $A$ and $\sigma$.}
        \label{fig:fit_A_sigma}
    \end{subfigure}
    \caption{Fitting results for the couple of parameters $\phi_0$ and $\alpha$ (on the \textbf{Left}) and for $A$ and $\sigma$ (on the \textbf{Right}). On both sides, we show on top the fitting plots, while on the bottom we present the residual for each fitting formula, defined as the difference between the data points and the corresponding fitting points.}
    \label{fig:fit_comparison}
\end{figure}

In order to simplify our analysis, we want to reduce the parameter space under study, and to do so we search for relations amongst the parameters. We start by considering the couple $\phi_0 \,\,vs \,\,\alpha$, since they control the velocity, i.e. the kinetic energy with which the field reaches the bump. We fix $A$, $\sigma$ and $\delta$, and for each value of $\alpha\in [1/3, 1.0]$, we keep increasing $\phi_0$ until the field is not capable of passing through the bump, while keeping the total number of e-folds of inflation fixed at $80$. In this way, we can identify the largest value of $\phi_0$ allowed by the dynamics, corresponding to the longest USR phase and to the largest amplification of the Power Spectrum. We then fit the obtained curve $\phi_{0,\,max}(\alpha)$ with different functions and make a $\chi^2$ test to find the best fit. The results are shown in Fig.\ref{fig:fit_phi0_alpha}, together with their residuals. The best fit is represented by a power law of the form $\phi_0 = a*\alpha^b$, with $a= 4.95625866\,,\, b=0.38625$, which we will approximate to $a\approx5\,,\,b\approx0.4$. We have also tested these fit results for a different value of $\delta$, leading to the same outcome and hence confirming that the presence of the singular part of the potential doesn't affect the dynamics at the bump, only at the CMB scale. 

We proceeded similarly to find a relation between $A$ and $\sigma$, the two parameters that control how much time the inflaton needs to pass through the bump, and therefore how long the USR period lasts. A longer USR duration implies that more scales will exit the horizon during this phase and they will experience the super-horizon amplification, leading to a wider and more enhanced power spectrum. We vary $\sigma\in [0.001, 0.06]$ and find the corresponding value of $A$ that maximizes the peak of $\pzeta$. With the results, we performed a best-fit analysis, arriving at the conclusion that the relation between $A$ and $\sigma$ is best described by a linear parametrisation, with $A=a\sigma+b$ and $a=0.0950,\,b=0.0004 \implies a\approx0.1,\,b\approx0$. The results for these two parameters are presented in Fig.\ref{fig:fit_A_sigma}. The same conclusion was obtained when performing this procedure while changing $\delta$ and $\alpha$ separately.

\bibliographystyle{unsrt} 
\bibliography{BIBLIOGRAPHY}

\end{document}